\documentclass[aps,pre,twocolumn,letterpaper,superscriptaddress,amsmath,amssymb,10pt]{revtex4-2}

\usepackage[T1]{fontenc}
\usepackage[utf8]{inputenc}
\usepackage{amsmath}
\usepackage{amssymb}
\usepackage{graphicx}
\usepackage{xr-hyper}
\usepackage{hyperref}
\usepackage{mathtools}
\usepackage{enumitem}
\usepackage{booktabs}
\usepackage{tikz}
\usetikzlibrary{arrows.meta,fadings,calc}

\newcommand{\I}{\mathcal{I}}
\newcommand{\R}{\mathbb{R}}
\newcommand{\bigO}{\mathcal{O}}
\newcommand{\J}{\mathcal{J}}
\newcommand{\Ihat}{\hat{\mathcal{I}}}
\newcommand{\Mhat}{\hat{M}}
\newcommand{\Dhat}{\hat{D}}

\newcommand{\norm}[1]{\lVert#1\rVert}
\newcommand{\E}[1]{\left\langle #1 \right\rangle}
\newcommand{\EZ}[1]{\left\langle #1 \right\rangle_Z}
\newcommand{\Ew}[1]{\left\langle #1 \right\rangle_\omega}
\newcommand{\Ewy}[1]{\left\langle #1 \right\rangle_{\omega\mid y}}
\newcommand{\Ey}[1]{\left\langle #1 \right\rangle_y}
\newcommand{\tphi}{\tilde{\phi}}
\newcommand{\SMref}[1]{Sec.~\ref{SM-#1} of the Supplemental Material}
\IfFileExists{SloppyStochastics_SM.aux}{}{\typeout{No file SloppyStochastics_SM.aux.}}

\tikzset{
  fe/.style={color=red!70!black},
  ir/.style={color=blue!70!black},
  pth/.style={color=green!50!black},
  hn/.style={inner sep=1.5pt, font=\footnotesize},
  hl/.style={gray!70, line width=0.5pt},
  gone/.style={text=gray!45},
  goneline/.style={gray!35, line width=0.5pt, densely dotted},
}
\newcommand{\cartoontrace}{%
  \fill[gray!15, path fading=east] (0,0) .. controls (1.3,-0.9) and (2.9,-1.0) .. (4.6,-1.0)
    -- (4.6,1.5) .. controls (2.8,1.5) and (1.0,1.0) .. (0,0);
  \draw[ir, line width=1.3pt] (0,0) .. controls (1.3,-0.9) and (2.6,-0.98) .. (3.6,-1.0);
  \draw[ir, line width=1.3pt, densely dashed, -{Stealth[length=4pt]}] (3.6,-1.0) -- (4.6,-1.0);
  \fill (0,0) circle (2pt);
  \node[left] at (0,0) {$Z \equiv 0$};
  \node[ir] at (2.1,-1.3) {irreversible binding};
  \draw[pth, line width=0.9pt, -{Stealth[length=4pt]}] (1.8,0.15) -- (3.0,1.25);
  \node at (1.8,0.15) {$\star$};
  \node[fe, font=\scriptsize, right] at (3.0,1.3) {fast eq.\ at $\infty$};
}
\newcommand{\cartoonoutput}{%
  \fill[gray!15] (0,0) .. controls (1.3,1.3) and (2.9,1.3) .. (4.2,0)
                       .. controls (2.9,-0.9) and (1.3,-0.9) .. (0,0);
  \draw[fe, line width=1.3pt] (0,0) .. controls (1.3,1.3) and (2.9,1.3) .. (4.2,0);
  \draw[ir, line width=1.3pt] (0,0) .. controls (1.3,-0.9) and (2.9,-0.9) .. (4.2,0);
  \fill (0,0) circle (2pt);
  \fill (4.2,0) circle (2pt);
  \node[left] at (0,0) {$Z \equiv 0$};
  \node[below, xshift=4pt] at (4.2,-0.05) {$Z \equiv N_{\mathrm{mol}}$};
  \node[fe] at (2.1,1.25) {fast equilibrium};
  \node[ir] at (2.1,-0.95) {irreversible binding};
  \draw[pth, line width=0.9pt] (1.8,0.15) -- (2.1,0.975);
  \fill[pth] (2.1,0.975) circle (1.6pt);
  \node at (1.8,0.15) {$\star$};
  \node[pth, font=\scriptsize, left] at (1.95,0.6) {$2.32$};
}
\newcommand{\hassecomplex}[1]{%
  \node[hn] (top) at (1,2) {$(k_f, k_r)$};
  \node[hn, ir] (ir) at (2,1) {$k_f$};
  \node[hn] (z0) at (0,0) {$Z \equiv 0$};
  \ifnum#1=0
    \node[hn, fe] (fe) at (0,1) {$K_{\mathrm{eq}}$};
    \node[hn] (zn) at (2,0) {$Z \equiv N_{\mathrm{mol}}$};
    \foreach \a/\b in {top/fe,top/ir,fe/z0,fe/zn,ir/z0,ir/zn} \draw[hl] (\a) -- (\b);
  \else
    \node[hn, gone] (fe) at (0,1) {$K_{\mathrm{eq}}$};
    \node[hn, gone] (zn) at (2,0) {$Z \equiv N_{\mathrm{mol}}$};
    \foreach \a/\b in {top/fe,fe/z0,fe/zn,ir/zn} \draw[goneline] (\a) -- (\b);
    \foreach \a/\b in {top/ir,ir/z0} \draw[hl] (\a) -- (\b);
  \fi
}

\begin{document}

\title{Sloppy Stochastics: Information Geometry \\
       of Simulation-Based Models}

\author{Mark K.~Transtrum}
\thanks{These authors contributed equally to this work.}
\affiliation{Cross Stream Consulting, Springville, UT 84663, USA}
\affiliation{Cross Stream Bioanalytics, Salt Lake City, UT 84115, USA}
\email{mark@cross-stream.ai}

\author{Michael Kagan}
\thanks{These authors contributed equally to this work.}
\affiliation{SLAC National Accelerator Laboratory, 2575 Sand Hill Road,
             Menlo Park, CA 94025, USA}

\author{Livia Huang}
\affiliation{Department of Biophysics, Johns Hopkins University, Baltimore,
             Maryland 21218, USA}

\author{Tahir I.~Yusufaly}
\affiliation{Department of Radiology and Radiological Sciences, Johns Hopkins
             School of Medicine, Baltimore, MD 21287, USA}
\email{tyusufa2@jhmi.edu}

\begin{abstract}
Sloppy model analysis and the Manifold Boundary Approximation Method (MBAM), which uses sloppiness to construct interpretable reduced models, are built on information geometry.
In this framework, the Fisher Information Matrix (FIM) is a Riemannian metric on the parameter space of a family of probability distributions, and the boundaries of the model manifold are the reduced models.
Calculating the FIM requires the score of that family (the parameter gradient of its log-density), so previous work has been primarily confined to models whose likelihood exists in closed form.
That excludes the large class of models defined only by Monte Carlo simulation, such as Gillespie kinetics, event generators, and agent-based dynamics, whose output density is a marginal over unobserved execution histories and is intractable in principle.
We present a method that computes the FIM of such simulators, together with the connections that geodesics require, from quantities the simulator produces on every run, at three resolutions of a run.
Because the probability of the full execution trace is known exactly, its information follows by automatic differentiation.
For outputs recorded through known measurement noise, importance sampling on a single forward ensemble returns the expected information.
When the output itself is recorded, projecting its unavailable score onto a basis of observables gives $\Ihat = D^\top M^{-1} D$, where $M$ is the covariance of the basis and $D$ its parameter sensitivity, both estimable from simulation alone.
This estimator is a lower bound on the information that increases monotonically as observables are added, and it reproduces the classical sensitivity formula $J^\top \Sigma^{-1} J$ where that formula applies.
On eight simulators with exact references, the estimators converge to their targets with errors of the size and sign the theory predicts.
As an application, we show that coarse-graining a run, which can only lose information, can create manifold boundaries and so change which reduced models a simulator has.
In a Gillespie binding reaction the fast-equilibrium limit lies at finite information distance from the full model when the run is resolved to molecule counts at a few times, and at infinite distance when it is resolved to every reaction event.
Geodesics integrated from simulation samples find this boundary, and the missing information that creates it also sets the computational cost of approaching it.
\end{abstract}

\maketitle

\section{Introduction}
\label{sec:intro}

Mathematical models of complex systems are typically far more complicated than the behavior they are built to reproduce.
Their predictions depend sharply on a few parameter \emph{combinations} and hardly at all on many others, so data cannot constrain every parameter independently, and an effective theory with fewer parameters reproduces the same behavior to within the accuracy that matters.
This phenomenon, called \emph{sloppiness}, has been documented in systems biology, statistical physics, chemical kinetics, and engineering; its signature is an eigenvalue spectrum of the Fisher Information Matrix (FIM) spread roughly uniformly over many decades~\cite{Brown2003,Waterfall2006,Gutenkunst2007,Machta2013,Transtrum2015}.
The FIM is a Riemannian metric on parameter space~\cite{Amari2000}, and the manifold of model predictions it describes is typically bounded, with hierarchical widths~\cite{Transtrum2011}.
The Manifold Boundary Approximation Method (MBAM) follows a geodesic along the sloppiest direction until the manifold ends at a boundary, where some parameter combination reaches a limit that collapses the computation: a fast reaction becomes instantaneous, a weak coupling negligible, or a ratio the only identifiable quantity~\cite{Transtrum2014,Transtrum2015}.
Each boundary is a reduced model that retains the relevant physical content.

MBAM needs the FIM along a path through parameter space, together with its parameter derivatives, which enter the geodesic equation as a connection.
The FIM is the covariance of the score, the parameter gradient of the log-density of the random quantity in question.
In a Gillespie simulation~\cite{Gillespie1977}, a Monte Carlo event generator, or an agent-based epidemic model, the output is produced by a long sequence of internal random choices that the simulator never records, and its density is a marginal over those histories that is intractable in principle, the intractability that defines simulation-based inference~\cite{Cranmer2020}.
The established routes to the Fisher information of a stochastic model need a state space small enough to enumerate, as master-equation methods do~\cite{Munsky2006,Fox2019}, fluctuations small enough for the linear noise approximation~\cite{Komorowski2011}, measurement noise to condition on~\cite{Poyiadjis2011,Rao2013,Golightly2011}, or a density estimate of the output whose cost grows with its dimension~\cite{NaumannWoleske2026}, and a general simulator supplies none of these.

\begin{figure*}[t]
\centering
\begin{tikzpicture}[
  var/.style={draw, rounded corners=2pt, fill=gray!8, align=center,
              minimum height=1.0cm, inner sep=3pt, font=\small},
  info/.style={draw, rounded corners=3pt, text width=4.0cm, align=flush center,
               inner sep=4pt, font=\footnotesize, minimum height=2.6cm},
  wide/.style={draw, rounded corners=3pt, align=center, inner sep=4pt,
               font=\footnotesize, text width=14.5cm},
  map/.style={-{Stealth[length=5pt]}, line width=0.8pt},
  feed/.style={-{Stealth[length=4pt]}, line width=0.6pt, gray!70!black},
  lab/.style={font=\scriptsize, align=center},
  ord/.style={font=\small},
]
  \node[var, minimum width=0.8cm] (th) at (-0.3,0) {$\theta$};
  \node[var, minimum width=3.0cm] (w) at (3.6,0) {trace $\omega = \{u_m\}$\\[1pt] $P_\theta(\omega) = \prod_m q_m(u_m \mid \theta, h_m)$};
  \node[var, minimum width=3.0cm] (z) at (8.85,0) {output $Z = F(\omega;\theta)$\\[1pt] $p_\theta$, pushforward of $P_\theta$};
  \node[var, minimum width=3.0cm] (y) at (14.1,0) {data $y$\\[1pt] $p^\eta_\theta(y) = \langle \eta(y \mid Z) \rangle_\omega$};
  \draw[map] (th) -- node[lab, above] {decisions} node[lab, below] {$u_m$} (w);
  \draw[map] (w) -- node[lab, above] {readout $F$} (z);
  \draw[map] (z) -- node[lab, above] {instrument\\$\eta(y \mid Z)$} (y);
  \node[wide, fill=green!6] (ens) at (8.85,-1.35) {%
    \textbf{one forward ensemble at $\theta$}: $n$ independent runs, each returning
    $Z$, $Z_a$, $Z_{ab}$, \mbox{$\ell_a = \partial_a \log P_\theta(\omega)$, $\partial_b \ell_a$}};
  \draw[map] (th.south) |- (ens.west);
  \node[info, anchor=north] (J) at (3.6,-2.15) {%
    \textbf{trace information}\\[1pt]
    $\J = \langle \ell_a \ell_b \rangle_\omega$\\[2pt]
    exact, by automatic\\differentiation of $\log P_\theta(\omega)$\\[2pt]
    {\color{gray}Sec.~\ref{sec:trace}}};
  \node[info, anchor=north] (I) at (8.85,-2.15) {%
    \textbf{output information}\\[1pt]
    $\I = \langle s_a s_b \rangle_Z$, $s_a = \langle \ell_a \mid Z \rangle$\\[2pt]
    projection on a basis $\phi(Z)$:\\
    $D^\top M^{-1} D \preceq \I$\\[2pt]
    {\color{gray}Sec.~\ref{sec:theory}}};
  \node[info, anchor=north] (Ie) at (14.1,-2.15) {%
    \textbf{data information}\\[1pt]
    $\I^\eta = \langle s^\eta_a s^\eta_b \rangle_y$, $s^\eta_a = \langle L_a \rangle_{\omega \mid y}$\\[2pt]
    importance sampling on\\the same ensemble;\\
    errs toward $\J$ as $\eta \to 0$\\[2pt]
    {\color{gray}Sec.~\ref{sec:noisy}}};
  \foreach \b in {J,I,Ie} \draw[feed] (ens.south -| \b.north) -- (\b.north);
  \node[ord] (o1) at ($(J.east)!0.5!(I.west)+(0,0.15)$) {$\succeq$};
  \node[ord] (o2) at ($(I.east)!0.5!(Ie.west)+(0,0.15)$) {$\succeq$};
  \node[lab, anchor=south] at (o1.north) {score-\\only};
  \node[lab, anchor=south] at (o2.north) {always};
  \draw[feed, gray] ($(o2.south)+(0.35,-0.25)$) -- node[lab, below=1pt, text=gray] {$\eta \to 0$} ($(o2.south)+(-0.35,-0.25)$);
  \node[wide, fill=blue!5, anchor=north] (geo) at (8.85,-5.35) {%
    \textbf{geometry from the same ensemble}: metric and connection $\Gamma$ at the chosen resolution
    {\color{gray}(Secs.~\ref{sec:geometry}, \ref{sec:connections})}\\[2pt]
    $\longrightarrow$ geodesic step \mbox{$\ddot\theta^\mu + \Gamma^\mu_{\nu\beta}\dot\theta^\nu\dot\theta^\beta = 0$}
    $\longrightarrow$ boundary limits of the model manifold
    {\color{gray}(Sec.~\ref{sec:geodesics})}};
  \foreach \b in {J,I,Ie} \draw[feed] (\b.south) -- (geo.north -| \b.south);
  \draw[map, rounded corners=6pt] (geo.west) -| (-1.0,0) -- (th.west);
  \node[lab, rotate=90] at (-1.25,-3.4) {fresh ensemble at the new $\theta$};
\end{tikzpicture}
\caption{%
  \textbf{Sloppy statistics at a glance.}
  Top: one run of a Monte Carlo simulator.
  Random decisions $u_m$, drawn from conditional laws $q_m$ that may depend on the parameters $\theta$, form the execution trace $\omega$; deterministic readout $F$ gives the output $Z$, and a measurement with noise $\eta$ gives the data $y$.
  The trace, output, and data are three resolutions of the same run (Section~\ref{sec:problem}).
  Every estimate uses one ensemble of $n$ runs at $\theta$, each returning the output, its derivatives, and the trace score $\ell_a$ (green box).
  Middle: the Fisher information at each resolution.
  The trace information $\J$ is computed exactly from the known $\log P_\theta(\omega)$.
  The data information $\I^\eta$ has a score $s^\eta_a$ that is the average, over histories consistent with $y$, of the score $L_a$ of the pair $(\omega, y)$, computed by importance sampling on the same ensemble.
  The output information $\I$ has a score $s_a$ that is projected onto a basis $\phi(Z)$, with $M$ the covariance of the basis and $D$ its sensitivity.
  Coarser resolutions carry less information, as the symbols $\succeq$ indicate (Section~\ref{sec:levels}); the arrow marks the noiseless limit, where the projection takes over.
  Bottom: geodesics require the metric and connection at a specific resolution.  Each geodesic step requires a fresh ensemble at every new $\theta$ until the geodesic reaches a boundary of the model manifold.%
}
\label{fig:overview}
\end{figure*}
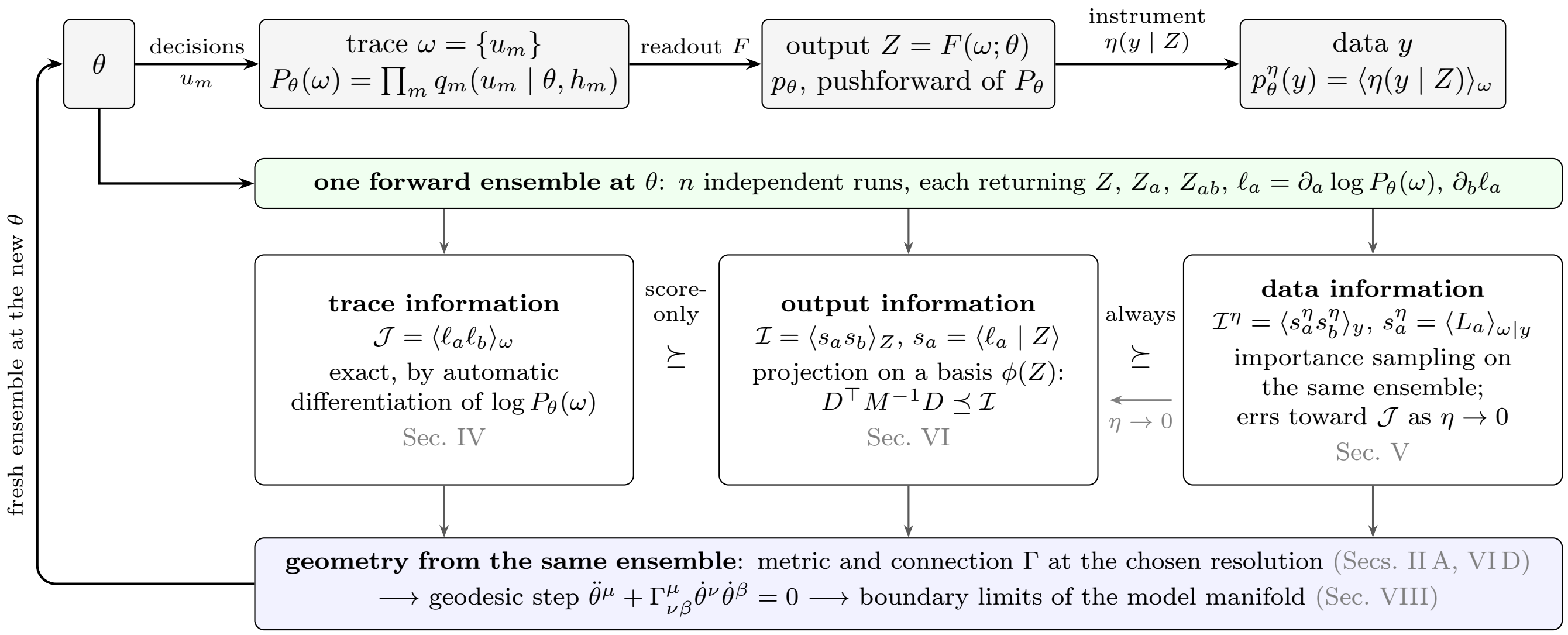

The main result of this paper is a family of methods for computing the Fisher information of a stochastic simulator, and the connection that geodesics require, by Monte Carlo over the simulator's own runs.
We compute both at three resolutions of a simulation: the full execution trace, a coarser set of simulation output, and experimental data convolved with a noisy measurement process.
The trace information is exact, because the simulator knows the probability of every random choice it makes.
For noisy data, Fisher's identity writes the score as an average over histories, which we compute by importance sampling on a single forward ensemble.
For the output, which has neither a tractable likelihood nor noise to condition on, we project the unavailable score onto a basis of observables; the result is a lower bound on the information that increases monotonically with the basis and reduces to the classical $J^\top \Sigma^{-1} J$ where that formula applies.
Figure~\ref{fig:overview} summarizes the three estimators and how they feed the geometry.

Few of the ingredients of our derivation are new in isolation: the likelihood-ratio identity underlies stochastic gradient estimation~\cite{Williams1992,Glynn1990,Mohamed2020}, Fisher's identity and the missing-information principle are classical~\cite{OrchardWoodbury1972,Louis1982}, and importance sampling and Galerkin projection are standard.
The manuscript combines these to calculate a metric and a connection estimated by Monte Carlo accurately enough to integrate geodesics and perform model reduction by manifold boundaries (MBAM).
We validate all three estimators against exact references on eight simulators.

Having the information at more than one resolution lets us ask how the geometry of a model depends on the resolution at which it is viewed.
Sloppiness is a property of a mechanism together with that resolution: a complete microscopic description of a system may distinguish all of its internal parameters, and a hierarchical spectrum only emerges once the same system is viewed through a reduced set of observables, a phenomenon known as parameter space compression~\cite{Machta2013}.
We apply the method to a stochastic binding reaction simulated with the Gillespie algorithm and find that compression affects not only the local geometry but also the global structure of the manifold's boundaries, and therefore which approximate models are available.
Coarse-graining loses information, a classical fact, so it can create manifold boundaries but never remove one.
Whether an approximation is a boundary, and how far away it lies, depends on the resolution at which a run of the simulator is recorded.
For the binding reaction, the fast-equilibrium approximation lies at finite Fisher distance from the full model when the run is resolved to molecule counts at a few fixed times, and at infinite distance when it is resolved to every reaction event (Fig.~\ref{fig:complex}).
The missing information that creates such a boundary also sets the computational cost of detecting it.
In a Gillespie simulation the trace information counts the events the simulator must generate, so a sloppy direction (large missing information) is also an expensive simulation.

The rest of this paper is organized as follows.
Section~\ref{sec:background} defines the geometry and states the problem.
Section~\ref{sec:levels} states the principle that orders the resolutions of a run and its consequence for manifold boundaries.
Sections~\ref{sec:trace}, \ref{sec:noisy}, and~\ref{sec:theory} estimate the trace, noisy, and noiseless information, in order of increasing difficulty.
Section~\ref{sec:validation} reports the numerical validation, Section~\ref{sec:geodesics} the boundary structure and its cost, and Section~\ref{sec:discussion} prior work and limitations.
Supporting material, including the finite-sample bias analysis, is in the Supplemental Material.

\section{Fisher information for Monte Carlo simulators}
\label{sec:background}

\subsection{Information geometry and MBAM}
\label{sec:geometry}

We define a model as a map from parameters $\theta \in \R^N$ to a probability distribution $p_\theta$ over an observable $Z \in \R^d$.
Writing $s_\mu = \partial \log p_\theta(Z)/\partial\theta_\mu$ for the \emph{output score}, the Fisher Information Matrix (FIM) is
\begin{align}
  \label{eq:fimdef}
  \I_{\mu\nu}(\theta) & = \E{ s_\mu\, s_\nu },
\end{align}
where $\E{\cdot}$ denotes expectation over $Z \sim p_\theta$.
Under reparameterization the FIM transforms as a covariant rank-2 tensor, so \eqref{eq:fimdef} defines a Riemannian metric on parameter space, the starting point of information geometry~\cite{Amari2000}.
The manifold of distributions $p_\theta$ is typically bounded, with widths spread roughly geometrically across many decades, and this global structure is detected locally by the eigenvalues of the FIM~\cite{Transtrum2011}: eigenvectors with large eigenvalues are the
stiff parameter combinations, those with small eigenvalues the sloppy ones.

MBAM exploits this anisotropy~\cite{Transtrum2014}.
Starting from nominal parameter values such as a best fit, one integrates a geodesic of \eqref{eq:fimdef} along the sloppiest eigendirection.
Because the manifold is thin in that direction, the geodesic reaches a boundary in finite length, where some parameter or parameter combination attains a limiting value.
Evaluating that limit analytically collapses part of the model's internal computation and produces a reduced model with one fewer parameter.
Repeating the procedure generates a hierarchy of such approximations.
The width of the manifold along the collapsed direction measures the quality of each approximation: when it is much less than one, the bias introduced by the reduced model is much smaller than the fluctuations in $Z$.

A geodesic is determined by a connection as well as by the metric.
The natural family on a statistical manifold is Amari's $\alpha$-connections~\cite{Amari2000},
\begin{align}
  \label{eq:alphaconn}
  \Gamma^{(\alpha)}_{\mu\nu,\beta}
    = \E{ \Bigl( \partial_\mu\partial_\nu \log p_\theta
      + \tfrac{1-\alpha}{2}\, s_\mu s_\nu \Bigr) s_\beta } .
\end{align}
The member $\alpha = 0$ is the Levi-Civita connection of the Fisher metric, and $\alpha = \pm 1$ are the exponential and mixture connections, which are dual to one another with respect to the metric.
MBAM integrates geodesics of the Levi-Civita connection,
\begin{align}
  \label{eq:geodesic}
  \ddot\theta^\mu + \Gamma^\mu_{\nu\beta}\,\dot\theta^\nu\dot\theta^\beta = 0,
  \qquad
  \Gamma^\mu_{\nu\beta} = \bigl(\I^{-1}\bigr)^{\mu\kappa}\,
    \Gamma^{(0)}_{\nu\beta,\kappa} .
\end{align}

The familiar case is a deterministic prediction observed with additive noise,
\begin{align}
  \label{eq:ansatz}
  Z = f(\theta) + \varepsilon,
  \qquad \varepsilon \sim \mathcal{N}(0,\Sigma),
\end{align}
with $\Sigma$ fixed, for which \eqref{eq:fimdef} evaluates to
\begin{align}
  \label{eq:fimdet}
  \I = J^\top \Sigma^{-1} J,
  \qquad J = \frac{\partial f}{\partial\theta}.
\end{align}
This formula appears to involve no probability distribution at all, and it is sometimes taken as the definition of the FIM for a deterministic model.
The deterministic calculation in fact supplies the mean of the observations $Z \sim \mathcal{N}( f(\theta), \Sigma)$, and all of the stochasticity has been absorbed into $\Sigma$.
This \emph{deterministic limit} is an appropriate modeling choice when the intrinsic fluctuations of the physical variables are small compared with the measurement noise.
Appendix~\ref{app:largenoise} makes that condition quantitative by convolving random model outputs with a noisy measurement process.
We recover \eqref{eq:fimdet} again in Section~\ref{sec:properties}, where it is the exact output of the projection estimator with a linear basis.

\subsection{Problem statement}
\label{sec:problem}

A Monte Carlo simulator produces random output by making a sequence of random decisions.
At the $m$-th decision it draws an outcome $u_m$ from a conditional law $q_m(\,\cdot \mid \theta, h_m)$, which may depend on the parameters $\theta \in \R^N$ and on the history $h_m$ of everything decided earlier.
We call the complete record $\omega = \{u_m\}$ of these outcomes the \emph{execution trace}.
Its probability $P_\theta(\omega)$ is the product of the local laws,
\begin{align}
  \label{eq:tracelogp}
  \log P_\theta(\omega) = \sum_m \log q_m(u_m \mid \theta, h_m),
\end{align}
where the number of terms may vary from run to run.
From the trace the simulator computes an output
\begin{align}
  \label{eq:outputmap}
  Z = F(\omega;\theta) \in \R^d.
\end{align}
The output distribution $p_\theta$ is the pushforward of $P_\theta$ through $F$, $p_\theta(A) = P_\theta\bigl(F^{-1}(A)\bigr)$ for measurable $A$.
This is the formal statement of what every Monte Carlo calculation relies on, that averages over simulated traces are averages over the output:
\begin{align}
  \label{eq:pushforward}
  \EZ{\varphi(Z)} = \Ew{\varphi \circ F}.
\end{align}

The output density $p_\theta$ is not available in closed form, but everything on the trace side is.
We assume a simulator interface that exposes trace-side quantities and derivatives.
Specifically, each run returns the output $Z$ and its pathwise derivatives $Z_a = \partial_a Z$ and $Z_{ab}$, together with the \emph{trace score} $\ell_a = \partial_a \log P_\theta(\omega)$ and its derivative $\partial_b \ell_a$.
(Here and below $\partial_a$ abbreviates $\partial/\partial\theta_a$, and $\ell = \log P_\theta(\omega)$ always refers to the trace since the output log-density is assumed inaccessible.)
These trace quantities are calculated for each realized run.
Freezing the outcomes $\{u_m\}$ and histories $\{h_m\}$ of a run at their sampled values turns \eqref{eq:tracelogp} into an ordinary function of $\theta$, which automatic differentiation handles directly:
\begin{align}
  \label{eq:traceaccum}
  \ell_a = \sum_m \partial_a \log q_m(u_m \mid \theta, h_m),
  \quad
  \partial_b \ell_a = \sum_m \partial_b\partial_a \log q_m .
\end{align}
In practice, each term can be accumulated as the run proceeds or recovered from the stored trace afterwards.
Discrete decisions cause no difficulty: they enter only through \emph{which} distribution is evaluated.
This interface does not require rerunning the simulator at other parameter values, and it applies equally to discrete branching, continuous noise, continuous-time Markov chains, and hybrid ODE--stochastic systems.

Parameters can affect a simulator in two places: in the distributions $q_m$ of its random draws, or in the deterministic computation $F$ applied to them.
In the \emph{pathwise} regime ($\ell_a \equiv 0$, $Z_a \neq 0$) only the second happens; sampling $Z = \mu(\theta) + \sigma(\theta)\varepsilon$ at fixed $\varepsilon$ is the elementary example.
In the \emph{score-only} regime ($\ell_a \neq 0$, $Z_a \equiv 0$) only the first happens.
Gillespie simulations are an example of score-only.
Parameters control which reactions fire and when, but do not affect how those reactions are aggregated into discrete particle counts at a given time.
Generic simulators are \emph{mixed}, with both $Z_a$ and $\ell_a$ nonzero.
Our test suite (Section~\ref{sec:testsuite}) includes examples of all three types.

Experimental measurements of a system do not record $Z$ exactly, so we model data through a known emission density $\eta(y \mid Z)$ that does not depend on $\theta$.
The most common case is additive Gaussian noise, $y = Z + \varepsilon$ with $\varepsilon \sim \mathcal{N}(0,\Sigma)$.
The data then have density
\begin{align}
  \label{eq:noisymarginal}
  p^\eta_\theta(y) = \Ew{ \eta\bigl(y \mid F(\omega;\theta)\bigr) } .
\end{align}
The noise could be drawn as one more random decision at the end of a run, so the distinction between $y$ and $Z$ can be blurry.
One distinction is how their informations are estimated.
Since $\eta$ is a closed-form density, $p^\eta_\theta$ is an ordinary expectation \eqref{eq:noisymarginal}, whereas $p_\theta$ exists only implicitly as a pushforward and has no such form; this difference separates the estimators of Sections~\ref{sec:noisy} and~\ref{sec:theory}.
In terms of physical modeling, $Z$ is the state of the system and $y$ a noisy reading of it by an experimental instrument.
The information geometry of $\I$ is intrinsic to the system, while that of $\I^\eta$ describes inference about the system from a noisy experiment.

A run together with its outputs and data produces the \emph{execution record}
\begin{align}
  \label{eq:record}
  R = (\omega, Z, y) .
\end{align}
We call each subset of its components a \emph{resolution} of the run.
Each component is a random variable, so each resolution has a joint distribution, which defines a statistical model and a corresponding Fisher information.
These informations answer different questions: how well experimental data inform the details of the physical process, how faithful an effective theory must be, and how fast the estimators converge.

At the resolution of the data, the information
\begin{align}
  \label{eq:noisyfim}
  \I^\eta_{ab} &= \Ey{ s^\eta_a(y)\, s^\eta_b(y) } ,
  \qquad s^\eta_a = \partial_a \log p^\eta_\theta ,
\end{align}
bounds what an experiment can estimate.
Note that the deterministic formula in \eqref{eq:fimdet} is $\I^\eta$ for the model \eqref{eq:ansatz}.
At the resolution of the output, the information $\I$ of \eqref{eq:fimdef} is a metric on distinguishable outputs, and it measures the bias that an effective approximate model introduces.
At the resolution of the trace, the \emph{trace information}
\begin{align}
  \label{eq:traceinfo}
  \J_{ab} = \Ew{ \ell_a\, \ell_b }
\end{align}
is a metric on the calculations that produce $Z$.
Of the four resolutions that combine components, this paper mainly uses the pair $(\omega, y)$, whose joint information $\J^\eta$ the importance-sampling estimator needs (Section~\ref{sec:noisyexpected}).

Our problem is to compute these informations, and the $\alpha$-connections that geodesics require, from the quantities the interface supplies.

\section{Coarse-graining and missing information}
\label{sec:levels}

The informations of Section~\ref{sec:problem} are related, because each coarser description of a run is computed from a finer one.
This section states that relation and three consequences the rest of the paper uses.
First, we establish an (partial) ordering of the three informations.
Next, we interpret the lost information for each link in that order.
Finally, we establish a rule for how the boundaries of the model manifold may change with resolution.

Let $T$ and $X$ be random variables with $T$ computed from $X$ independently of $\theta$.
This relationship may be either by a deterministic map (such as for $F$) or by a random one whose law does not depend on $\theta$ (such as the instrument noise $\eta$).
Then the parametric dependence of $T$ only enters through $X$, and the score of $T$ is the average of the score of $X$ over everything consistent with the observed $T$,
\begin{align}
  \label{eq:scoreaverage}
  s^T = \bigl\langle s^X \bigm| T \bigr\rangle .
\end{align}
This identity is what makes the estimators of Sections~\ref{sec:noisy} and~\ref{sec:theory} possible.
The score of the data is the average of the joint score over the runs that could have produced a datum, and the output score of a score-only simulator is the average of the trace score over the traces that end in a given output.
Both averages are taken over quantities the simulator supplies on every run.
The law of total covariance applied to \eqref{eq:scoreaverage} gives
\begin{align}
  \label{eq:dpi}
  \I_X = \I_T + \bigl\langle \mathrm{Cov}(s^X \mid T) \bigr\rangle ,
  \qquad\text{so}\qquad
  \I_T \preceq \I_X .
\end{align}
The information in $X$ is the information in $T$ plus the information averaged away.
This is the Fisher form of the data-processing inequality and of Blackwell's ordering of statistical experiments~\cite{Blackwell1953}.
The averaged part is the \emph{missing information} of the missing-information principle~\cite{OrchardWoodbury1972,Louis1982}.

We call any such map from $X$ to $T$ a \emph{coarse-graining}.
Just like averaging over short lengths or fast times, such maps discards detail, and so by \eqref{eq:dpi} each can only lose information about $\theta$.
The decimation of spins that produces parameter space compression in Ref.~\cite{Machta2013} is a coarse-graining in exactly this sense, and its coarse-grained metric is \eqref{eq:dpi} for an exponential family.

\subsection{The order of the informations}
\label{sec:threeinfos}

Dropping a component of the record $R$ never involves $\theta$, and neither does the instrument, which acts on the output alone.
The data are therefore a coarse-graining of the output for every simulator, and $\I^\eta \preceq \I$.

Whether the output is a coarse-graining of the trace depends on how the parameters enter the simulator.
For a score-only simulator the readout $F$ does not involve $\theta$, so the output score is the conditional average of the trace score,
\begin{align}
  \label{eq:marginalization}
  s_a(Z) = \Ew{\ell_a \mid Z},
\end{align}
and the three informations form a chain,
\begin{align}
  \label{eq:noisychain}
  \I^\eta \preceq \I \preceq \J .
\end{align}
When $\theta$ enters $F$, the output also records how it moves with $\theta$ at fixed decisions, which the trace does not, and $\J$ and $\I$ cannot be compared.
In the pathwise extreme, $\ell_a \equiv 0$ and the trace carries no information at all.
Appendix~\ref{app:recordinfo} orders all eight resolutions of the record for each kind of simulator.

The trace information is thus a property of the program as well as of the model it samples.
The family $\mathcal{N}(\theta,1)$ computed as $Z = \theta + \varepsilon$ is pathwise and has $\J \equiv 0$; drawn directly, it is score-only and has $\J = \I$.
Every way of writing one model gives the same $\I$ and $\I^\eta$.

\subsection{Missing information}
\label{sec:tracebound}

The missing information can be resolved direction by direction through the generalized eigenproblem
\begin{align}
  \label{eq:pencil}
  \I_T\, v = \lambda\, \I_X\, v .
\end{align}
Unlike the eigenvalues of $\I_T$ or $\I_X$ alone, generalized eigenvalues are invariant under reparameterization, and by \eqref{eq:dpi} they lie between 0 and 1.
Each $\lambda_i$ is the fraction of information that survives the coarse-graining along its own direction: 1 means nothing relevant was discarded in that direction, and 0 means $T$ recovers nothing that $X$ knows.
The complements $1 - \lambda_i$ are the fractions of missing information of the expectation--maximization literature~\cite{Dempster1977,MengRubin1991}.
Section~\ref{sec:geodesics} uses these eigenvalues to compare the trace and output geometries along each limit of the binding reaction.

The missing information is itself a Fisher metric, the Fisher information of the conditional law of $X$ given $T$.
It measures how much the parameters change the way a given value of $T$ came about, with that value held fixed.

For the trace and output of a score-only simulator, \eqref{eq:dpi} reads
\begin{align}
  \label{eq:tracebound}
  \J_{ab} = \I_{ab} + \Ew{ \mathrm{Cov}(\ell_a, \ell_b \mid Z) } ,
\end{align}
and the conditional law is the law of the histories that end in a given output.
For a process observed at a few times this is a \emph{bridge}, the process conditioned to pass through the observed values, and $\J - \I$ is the Fisher information of the bridge.
Bayesian methods for partially observed diffusions and jump processes sample bridges to fill in the unobserved path~\cite{RobertsStramer2001,Golightly2011,HobolthStone2009,Rao2013}, and their convergence slows as the fraction of missing information grows~\cite{MengRubin1991,RobertsStramer2001}.
Our estimators never sample a bridge: \eqref{eq:marginalization} is an average over one, and Section~\ref{sec:theory} computes it by projection from forward runs.
The size of the bridge information still matters.
It is the ceiling that the importance-sampling estimate approaches as the noise vanishes (Section~\ref{sec:noiselesslimit}), and the smallest eigenvalue of \eqref{eq:pencil} sets the number of runs an estimate of $\I$ needs (Section~\ref{sec:cost}).

\subsection{Boundaries}
\label{sec:traceboundaries}

A manifold boundary is a limit in parameter space that can be reached in finite Fisher length, and it is of interest as a physically interpretable reduced model with fewer parameters and a simpler simulation.
If one metric is everywhere smaller than another, $g \preceq g'$, then every path is shorter in $g$, and every boundary of the $g'$ geometry is also a boundary of the $g$ geometry.
Writing $\partial\mathcal{M}_g$ for the set of limits reachable in finite $g$-length, \eqref{eq:dpi} therefore gives
\begin{align}
  \label{eq:boundaryinclusion}
  \partial\mathcal{M}_{\I_X} \subseteq \partial\mathcal{M}_{\I_T}
\end{align}
whenever $T$ is a coarse-graining of $X$, and for a score-only simulator
$\partial\mathcal{M}_{\J} \subseteq \partial\mathcal{M}_{\I} \subseteq \partial\mathcal{M}_{\I^\eta}$.
Coarse-graining cannot remove a boundary.
It can create one, since each inclusion may be strict, and Section~\ref{sec:geodesics} illustrates this for a Gillespie simulation of a binding reaction.
The two geometries then have different reduced models, so the finer geometry is not a conservative stand-in for the coarser one.

\section{Estimating the trace information}
\label{sec:trace}

The trace is the only resolution at which the likelihood is always available.
With the trace score accumulated by \eqref{eq:traceaccum}, $\J$ and its $\alpha$-connections follow exactly, up to Monte Carlo error, and the pathwise derivative $Z_a$ is not needed.

Because $P_\theta$ is a normalized density in $\theta$, the standard score identities apply,
\begin{align}
  \label{eq:bartlett}
  \Ew{\ell_a} = 0,
  \qquad
  \Ew{ \partial_b \ell_a } = - \Ew{ \ell_a \ell_b } ,
\end{align}
the second being Bartlett's identity.
The trace information \eqref{eq:traceinfo} can therefore be estimated in either form.
Because $\J$ is an ordinary expectation of a sampled quantity, its only error is Monte Carlo error, and the standard apparatus of variance reduction applies.
Agreement between the two forms in \eqref{eq:bartlett} is a useful check on the accumulation.

The connections follow similarly.
Replacing $\log p_\theta$ by $\log P_\theta$ in \eqref{eq:alphaconn} gives
\begin{align}
  \label{eq:traceconn}
  \Gamma^{(\alpha)}_{ab,c}
    = \Ew{ (\partial_a \ell_b)\, \ell_c }
      + \tfrac{1-\alpha}{2}\, \Ew{ \ell_a\, \ell_b\, \ell_c } .
\end{align}
The full information geometry of the trace therefore comes from forward simulation alone.

\section{Noisy data: importance sampling}
\label{sec:noisy}

Unlike the pushforward density of $Z$, the likelihood \eqref{eq:noisymarginal} of noisy data can be computed, because its integrand can be evaluated on every trace.
Conditional sampling~\cite{Poyiadjis2011,Rao2013,Golightly2011} estimates its score at a realized dataset, with a separate conditioning run for each.
We use the forward law as a common proposal instead, so that the expected information and its connections follow from a single ensemble of forward simulations.

\subsection{The marginal score}
\label{sec:noisyscore}

The pair $(\omega, y)$ has joint density
$P_\theta(\omega)\,\eta\bigl(y \mid F(\omega;\theta)\bigr)$, whose score is
\begin{align}
  \label{eq:jointscore}
  L_a(\omega, y) = \ell_a + Z_a^\top\, \nabla_z \log \eta(y \mid Z) .
\end{align}
The second term vanishes for score-only simulators, and for Gaussian noise it equals $Z_a^\top \Sigma^{-1}(y - Z)$.
Differentiating \eqref{eq:noisymarginal} under the expectation gives Fisher's identity and its second-order companion,
\begin{align}
  \label{eq:fisheridentity}
  s^\eta_a(y) &= \partial_a \log p^\eta_\theta(y) = \Ewy{ L_a } , \\
  \label{eq:noisyS}
  S^\eta_{ab}(y) &= \frac{\partial_a\partial_b\, p^\eta_\theta(y)}{p^\eta_\theta(y)}
    = \Ewy{ \partial_a L_b + L_a L_b } ,
\end{align}
where $\Ewy{\cdot}$ denotes expectation under the posterior
$P_\theta(\omega \mid y) \propto P_\theta(\omega)\,\eta\bigl(y \mid F(\omega;\theta)\bigr)$.
The marginal score is the posterior average of the joint score, just as the output score \eqref{eq:marginalization} is the conditional average of the trace score.

\subsection{Connections and the joint information}
\label{sec:noisyexpected}

For the connection of \eqref{eq:noisyfim}, writing
$\partial_a\partial_b \log p^\eta_\theta = S^\eta_{ab} - s^\eta_a s^\eta_b$
leaves
\begin{align}
  \label{eq:noisyconn}
  \Gamma^{(\alpha)}_{ab,c}
    = \Ey{ \bigl(S^\eta_{ab} - \tfrac{1+\alpha}{2}\, s^\eta_a s^\eta_b\bigr)\,
           s^\eta_c } ,
\end{align}
so that the metric and every $\alpha$-connection are expectations over simulated data of the two posterior averages \eqref{eq:fisheridentity} and \eqref{eq:noisyS}.

The joint distribution has its own missing-information decomposition, which sets the error of the estimator below.
The joint score has conditional mean $s^\eta$ given $y$, by \eqref{eq:fisheridentity}, so the law of total covariance gives
\begin{align}
  \label{eq:noisybound}
  \J^\eta_{ab} = \I^\eta_{ab} + \Ey{ \mathrm{Cov}_{\omega\mid y}(L_a, L_b) } ,
\end{align}
where $\J^\eta_{ab} = \langle L_a L_b \rangle_{\omega,y}$ is the information of the joint distribution.
This is the missing-information principle with the data $y$ in place of the output $Z$.
Unlike \eqref{eq:tracebound} it needs no hypothesis on the output map, because the joint density carries $F(\omega;\theta)$ explicitly.
The noise term of the joint score \eqref{eq:jointscore} averages to zero over $y$ for a given run, so the two terms do not mix, and
\begin{align}
  \label{eq:jointinfo}
  \J^\eta_{ab} = \J_{ab} + \Ew{ Z_a^\top G(Z)\, Z_b } .
\end{align}
Here $G(z) = \langle \nabla_z \log \eta\, \nabla_z \log \eta^\top \rangle_{y \mid z}$ is the information that one datum carries about the output that produced it, and for Gaussian noise $G = \Sigma^{-1}$.
The joint information is the trace information plus what the data reveal about how the output moves with $\theta$, and it reduces to $\J$ for a score-only simulator whatever the noise.

\subsection{Estimation by importance sampling}
\label{sec:noisyIS}

Draw $n$ traces $\omega_i$ from the forward law and record $Z_i$ together with the trace quantities of Section~\ref{sec:problem}.
Each trace also supplies a synthetic datum $y_i \sim \eta(\cdot \mid Z_i)$, so a single ensemble provides both the data over which \eqref{eq:noisyfim} averages and the proposal for the posterior averages \eqref{eq:fisheridentity}.
With self-normalized weights
\begin{align}
  \label{eq:ISweights}
  w_{ij} = \frac{\eta(y_j \mid Z_i)}{\sum_{k \neq j} \eta(y_j \mid Z_k)} ,
  \qquad i \neq j ,
\end{align}
the estimator is
\begin{align}
  \hat s^\eta_a(y_j) &= \sum_{i \neq j} w_{ij}\, L_a(\omega_i, y_j) , \nonumber \\
  \label{eq:ISfim}
  \Ihat^\eta &= \frac{1}{n} \sum_{j} \hat s^\eta(y_j)\, \hat s^\eta(y_j)^\top .
\end{align}
The trace that generated $y_j$ is excluded from its own posterior average, so that the proposal is independent of the datum.
Applying the same weights to $\partial_a L_b + L_a L_b$ estimates $S^\eta$ by \eqref{eq:noisyS}, and the $\alpha$-connections \eqref{eq:noisyconn} follow similarly.
The cost is $n$ simulations and $\bigO(n^2)$ evaluations of $\eta$, with no conditioning run for any dataset.

The weights \eqref{eq:ISweights} are Nadaraya--Watson weights with kernel $\eta$, and $\hat s^\eta(y_j)$ is a local average of the joint score over the traces whose outputs lie within the noise width of $y_j$.
Apart from a ratio bias of order $1/n$, its variance is, in the standard delta-method approximation for self-normalized weights, $\mathrm{Cov}_{\omega\mid y}(L)/\mathrm{ESS}(y)$, where
$\mathrm{ESS}(y) = \bigl(\sum_i \eta(y \mid Z_i)\bigr)^2 / \sum_i \eta(y \mid Z_i)^2$
is the effective sample size.
Because \eqref{eq:ISfim} squares $\hat s^\eta$, that variance enters the metric as an upward bias,
\begin{align}
  \label{eq:ISbias}
  \bigl\langle \Ihat^\eta_{ab} \bigr\rangle
    \approx \I^\eta_{ab}
    + \Ey{ \frac{\mathrm{Cov}_{\omega\mid y}(L_a, L_b)}{\mathrm{ESS}(y)} } .
\end{align}
Its scale is the missing information of \eqref{eq:noisybound} diluted by the effective sample size.
So although $\I^\eta \preceq \I$ holds exactly, the estimate $\Ihat^\eta$ is not a lower bound at finite $n$.
Because $\mathrm{ESS}(y)$ varies by orders of magnitude across $y$, the dilution is an average over data, and the badly weighted minority sets the bias.
Section~\ref{sec:valnoisy} finds \eqref{eq:ISbias} accurate when the dilution is taken as the harmonic mean of the per-datum effective sample sizes, and an upper bound throughout.

For Gaussian noise and a continuous output whose density varies slowly on the scale of $\Sigma^{1/2}$,
\begin{align}
  \label{eq:ESSscaling}
  \mathrm{ESS}(y) \approx n\, p_\theta(y)\, (4\pi)^{d/2} \det\Sigma^{1/2} ,
\end{align}
which is the expected number of traces within the noise width of $y$.
Holding the error \eqref{eq:ISbias} fixed therefore requires $n \propto \det\Sigma^{-1/2}$, or $\sigma^{-d}$ for isotropic noise of scale $\sigma$: the curse of dimensionality of kernel regression.
Section~\ref{sec:valnoisy} measures \eqref{eq:ESSscaling} against the exact density and finds it accurate where the premise holds.
Section~\ref{sec:noiselesslimit} takes up discrete outputs, where it does not.

\subsection{The noiseless limit}
\label{sec:noiselesslimit}

As $\Sigma \to 0$ the noisy model becomes the model of Section~\ref{sec:problem}, and $\I^\eta$ increases toward $\I$.
The estimator, however, does not follow it.
Consider a score-only simulator with continuous output, so that $L_a = \ell_a$.
At fixed $n$ the weights \eqref{eq:ISweights} concentrate on the single trace whose output lies nearest $y_j$, $\hat s^\eta(y_j)$ becomes that trace's own score, and $\langle \Ihat^\eta \rangle$ approaches $\Ew{\ell\,\ell^\top} = \J$, which is \eqref{eq:ISbias} at unit effective sample size.
The estimator thus returns the ceiling of \eqref{eq:tracebound}, and systematically erasing the sloppiness we set out to calculate.
Including the generating trace in its own average reaches the same limit sooner, since then $w_{jj} \to 1$.
When the simulator has pathwise sensitivity the joint score itself diverges, $\J^\eta$ growing as $\Sigma^{-1}$, and the failure is worse.

Discrete outputs are more forgiving.
The weights then spread evenly over the traces whose output coincides with $Z_j$, and $\hat s^\eta(y_j)$ tends to the average of $\ell$ over them.
That is a histogram estimate of the conditional average $\Ew{\ell_a \mid Z}$, which is the output score, and it coincides with the indicator basis of Section~\ref{sec:theory}.
The limit is benign so long as every output value the simulator produces is shared by many traces.
Unfortunately, that condition fails quickly, since the number of distinct outputs grows geometrically with the number of observed components.

In this limit the output score remains well defined, but it can no longer be estimated \emph{locally}, from traces inside a window whose width is set by the noise.
The conditional average $\Ew{\ell_a \mid Z}$ is also the minimizer of $\Ew{(\ell_a - f(Z))^2}$ over functions $f$ of the output, and the importance weights solve that minimization one output value at a time.
Solving it instead over a fixed finite class of functions lets every trace inform the estimate at every output, so nothing degenerates as the window closes.
The tradeoff is that the result is a projection of the score rather than the score itself.
This means the sign of the systematic error reverses: while the local average errs upward toward $\J$, a  projection comes up short of $\I$.
Intuitively, independent measurement noise, blurs the intrinsic fluctuations of $Z$, and it is that blurring that keeps the importance sampling affordable.
When the information is dominated by the fluctuations in $Z$, we need another method which the next section develops.

\section{Noiseless output: likelihood-free projection}
\label{sec:theory}

This section gives an estimator of the output information $\I$ that needs only the forward ensemble, together with the connections that geodesics require.
The output has neither a tractable likelihood nor noise to condition on, and Section~\ref{sec:noiselesslimit} showed that its score cannot be estimated locally once the noise vanishes.
We therefore characterize the score globally, by its action on a finite set of test functions, and project it onto their span.
The result, $\Ihat = D^\top M^{-1} D$, is a lower bound on $\I$ computed without the output density.

\subsection{The weak form of the score}
\label{sec:tracescore}

Let $\phi = (\phi_1,\dots,\phi_K)^\top$ be a vector of test functions on output space, and define the \emph{feature moments} and their sensitivity,
\begin{align}
  \label{eq:featuremoment}
  \mu_\phi(\theta) & = \EZ{\phi(Z)},
  &
  D & = \partial_\theta\,\mu_\phi \in \R^{K\times N}.
\end{align}
Differentiating $\mu_\phi$ under the integral gives the score identity
\begin{align}
  \label{eq:weakderivative}
  D_a = \partial_a \EZ{\phi} = \EZ{ \phi\, s_a },
\end{align}
which expresses the sensitivity of observable moments as a correlation with the unknown score.
Applying the pushforward relation \eqref{eq:pushforward} to $\mu_\phi$ and differentiating on the \emph{simulator} side instead yields
\begin{align}
  \label{eq:reinforce}
  D_a = \underbrace{\Ew{ \nabla\phi \cdot Z_a }}_{\text{pathwise}}
      + \underbrace{\Ew{ \phi\, \ell_a }}_{\text{likelihood ratio}} ,
\end{align}
derived in Appendix~\ref{app:weakderiv}.
Equation~\eqref{eq:reinforce} is the likelihood-ratio identity of stochastic gradient estimation~\cite{Williams1992,Glynn1990,Mohamed2020}.
Its first term is a \emph{transport} term, which measures how the output moves as the parameters change along a fixed trace and is computed by automatic differentiation through the simulator's deterministic components (the reparameterization gradient~\cite{Kingma2014}).
The second is a \emph{reweighting} term, which measures how the probabilities of the traces change with the parameters.
In the pathwise and score-only regimes of Section~\ref{sec:problem} one term or the other vanishes.

Together, \eqref{eq:weakderivative} and \eqref{eq:reinforce} give the correlations of the score with $K$ test functions, computed without the score.
This is a \emph{weak} characterization of $s$, and the remaining task is to recover from it as much of $s$ as it determines.

\subsection{The Galerkin projection}
\label{sec:galerkin}

It is convenient to work with the centered features
\begin{align}
  \label{eq:centered}
  \tphi = \phi - \mu_\phi .
\end{align}
Centering costs nothing: since $\E{s_a} = 0$ and $\Ew{\ell_a} = 0$, both $\EZ{s_a \tphi} = D_a$ and $\Ew{\tphi\,\ell_a} = \Ew{\phi\,\ell_a}$ are unchanged.
It also reduces the variance of the Monte Carlo estimates (it is the baseline subtraction familiar from policy-gradient estimation) and gives the result below a cleaner interpretation.

Approximate each score component in the span of the centered basis,
\begin{align}
  \label{eq:scoreapprox}
  s_a \approx B_a^\top \tphi,
  \qquad B \in \R^{K\times N}.
\end{align}
Requiring the residual to be orthogonal to the basis gives the Galerkin (normal)
equations
\begin{align}
  \label{eq:projection}
  M B = D,
  \qquad
  M = \EZ{ \tphi\,\tphi^\top } \in \R^{K\times K},
\end{align}
where $M$, the overlap matrix of the centered basis, is also its covariance.
Solving $B = M^{-1}D$ and substituting into \eqref{eq:fimdef},
\begin{align}
  \I = \EZ{s\,s^\top} \approx B^\top M B
  \;\;\Longrightarrow\;\;
  \boxed{\;\Ihat = D^\top M^{-1} D\;}
  \label{eq:galerkinfim}
\end{align}
Every ingredient of \eqref{eq:galerkinfim} is estimable from simulation, $M$ as the sample covariance of the features and $D$ by \eqref{eq:reinforce}, and the output density never appears.

A second route exists for simulators that are smooth reparameterizations of fixed noise.
Conservation of probability in output space then gives $D$ from pathwise derivatives alone, with no trace score, and combined with Stein's identity it recovers the score pointwise rather than in projection, at the cost of two regressions and the loss of the lower bound below (Appendix~\ref{app:alternatives}).
It requires a continuous output and smooth pathwise derivatives, so it does not apply to discrete simulators such as the Gillespie algorithm.

\subsection{Properties of the projection}
\label{sec:properties}

The Galerkin solution \eqref{eq:galerkinfim} is the orthogonal projection of the score onto the span $V$ of the centered features, in the space $L^2(p_\theta)$ with inner product $\langle u,v\rangle = \EZ{uv}$ (Appendix~\ref{app:bound}), and nearly all properties of the estimator follow from this fact.
With $\Pi_V$ the projector onto $V$ and $s_v = \sum_a v_a s_a$ the directional score along $v \in \R^N$,
\begin{align}
  \label{eq:projnorm}
  v^\top \Ihat\, v = \norm{\Pi_V s_v}^2 ,
  \qquad
  v^\top \I\, v = \norm{s_v}^2 .
\end{align}

Since a projection is a contraction, $\norm{\Pi_V s_v} \le \norm{s_v}$ for every $v$, in follows that
\begin{align}
  \label{eq:lowerbound}
  \Ihat \preceq \I .
\end{align}
The deficiency is
\begin{align}
  \label{eq:deficiency}
  \I - \Ihat = \EZ{ (s - \Pi_V s)(s - \Pi_V s)^\top },
\end{align}
the covariance of the component of the score that the basis misses.
Truncating the basis can therefore only lose information.
Confidence regions built from $\Ihat$ are conservative, and a direction reported as stiff cannot be an artifact of the truncation, although a stiff direction may be missed if no observable in the basis responds to it.
Sampling error acts in the opposite direction.
At finite $n$ the sample estimate of \eqref{eq:galerkinfim} is biased upward, for a score-only simulator by an amount governed by $\J - \I$ (Section~\ref{sec:tracebound}; Appendix~\ref{app:bias}), so these statements apply to the estimate once that bias is small.

If $V \subseteq V'$ then $\norm{\Pi_V s_v} \le \norm{\Pi_{V'} s_v}$, so enriching the basis can only increase the recovered information,
$\Ihat_V \preceq \Ihat_{V'} \preceq \I$.
Equality $\Ihat = \I$ holds if and only if every score component lies in $V$, and $\Ihat \to \I$ as $V$ becomes dense in the space of centered square-integrable functions.
If $Z$ has finite support $\{z_1,\dots,z_K\}$, the indicators $\phi_k = \mathbf{1}_{Z=z_k}$ span every function on that support, and
\eqref{eq:galerkinfim} is exact up to sampling error.
Any further functions are then linearly dependent on the indicators as random variables, so $M$ is singular.
The pseudoinverse removes exactly those directions and leaves the estimate unchanged.
More generally, $\mathrm{rank}(\Ihat) = \mathrm{rank}(D)$ for every basis (Appendix~\ref{app:bound}), so an ill-conditioned or even singular $M$ can reduce precision but never create a manifold boundary.
Conversely, because $\Ihat \preceq \I$, every boundary of the true manifold is also a boundary of the estimated one.

Equation~\eqref{eq:galerkinfim} is also the asymptotic precision of the optimal generalized method-of-moments estimator built from the moment conditions $\E{\phi(Z)} = \mu_\phi(\theta)$~\cite{Hansen1982}, that is, the precision attainable by an experimenter who records only the chosen observables.
The bound \eqref{eq:lowerbound} is then the familiar statement that a finite set of moments is in general not sufficient.

The deterministic formula \eqref{eq:fimdet} is a special case.
Take the model \eqref{eq:ansatz} and the linear basis $\phi(Z) = Z$, so that $K = d$ and $\tphi = Z - f(\theta)$.
Then $M = \Sigma$ and, by \eqref{eq:reinforce}, $D = \partial_\theta \E{Z} = J$, giving
\begin{align}
  \Ihat = J^\top \Sigma^{-1} J = \I .
\end{align}
The bound \eqref{eq:lowerbound} is tight here because for a Gaussian the true score $s = J^\top\Sigma^{-1}(Z-f)$ already lies in the span of $\tphi$.
The same formula, with the mean output in place of $f$, is also the large-noise limit of the data information $\I^\eta$ for any simulator (Appendix~\ref{app:largenoise}).

More generally, \eqref{eq:galerkinfim} has the structure of \eqref{eq:fimdet} with $D$ in place of $J$ and $M$ in place of $\Sigma$.
The moment map $\mu_\phi:\theta \mapsto \EZ{\phi(Z)}$ embeds the statistical manifold into a space of observable moments; $D$ is the Jacobian of that embedding, and the precision matrix $M^{-1}$ defines a metric on moment space out of the fluctuation structure.
Equation~\eqref{eq:galerkinfim} is the pullback of that metric onto parameter space.
The statistical geometry of the model is thus inherited from the geometry of observable fluctuations, much as the parameter-space geometry of nonlinear least-squares models is induced by the geometry of residuals~\cite{Transtrum2011}.

\subsection{Second-order geometry and the \texorpdfstring{$\alpha$}{alpha}-connections}
\label{sec:connections}

The connections \eqref{eq:alphaconn} require second-order sensitivities which can be derived from the same construction.
The second derivatives $D^{(2)} = \partial^2_\theta\,\mu_\phi$ of the feature moments transfer to the simulator as $D$ does, using the output Hessian $Z_{ab}$ and the trace Hessian $\partial_b\ell_a$ that the interface supplies (Appendix~\ref{app:weakderiv}).
Projecting the second-order score onto the same basis, and the first-order score as before, gives (Appendix~\ref{app:connections})
\begin{align}
  \label{eq:connection}
  \Gamma^{(\alpha)}_{\mu\nu,\beta}
    \approx \bigl(D^{(2)}_{\mu\nu}\bigr)^\top M^{-1} D_\beta
      - \tfrac{1+\alpha}{2}\, T\bigl(B_\mu,B_\nu,B_\beta\bigr),
\end{align}
where $B = M^{-1}D$ and
\begin{align}
  \label{eq:amaritensor}
  T = \EZ{ \tphi \otimes \tphi \otimes \tphi }
\end{align}
is the third central moment of the features, Amari's skewness tensor expressed in the feature basis.

Geodesic integration needs less than the full connection.
The acceleration $a = -\I^{-1}\Gamma_{vv}$ of \eqref{eq:geodesic} contracts the connection twice with the current velocity, $\Gamma_{vv} = \Gamma^{(0)}(v,v,\cdot)$, so only the directional second derivatives $Z_{vv} = v^\top \partial^2_\theta Z\, v$ and $\ell_{vv} = v^\top \partial^2_\theta \log P_\theta\, v$ enter, at every resolution.
For the projection this means $D^{(2)}$ contracted along $v$, $\bigO(KN)$ rather than $\bigO(KN^2)$ second-order quantities per step.

\section{Numerical validation}
\label{sec:validation}

In this section we validate the methods developed in the preceding sections on simulators for which the Fisher information can be computed directly.
We demonstrate that the estimators of both the FIM and the connection converge to their targets at the predicted rate, that their errors have the magnitude and sign predicted by the theory, and that the lower bound of the projection is tight when the basis spans the score and loose when it does not.

\subsection{Test suite and references}
\label{sec:testsuite}

Our test suite has eight simulators, ranging from one-parameter families to a small reaction network (Table~\ref{tab:systems}).
It includes score-only, pathwise, and mixed simulators (Section~\ref{sec:problem}), so it exercises the two terms of \eqref{eq:reinforce} separately and together.
The Bernoulli, shifted normal, and univariate and bivariate normal families sample distributions directly, so they separate the estimator behavior from model complexity.
The Gaussian and bivariate mixtures have scores with a modal, non-polynomial structure and test the choice of basis (Section~\ref{sec:spectral}).
The sum-of-exponentials model (six decay parameters observed at ten times) is the canonical sloppy system and tests the estimators' ability to calculate ill-conditioned information matrices~\cite{Transtrum2010,Transtrum2011}.

\begin{table*}[t]
\centering
\caption{%
  \textbf{Test systems}.  $N$ is the number of parameters and $d$ the output dimension.
  ``$\J$ vs $\I$'' records the relation of the trace information to the output
  information: equal when the output is the trace, a ceiling for score-only
  simulators, identically zero for pathwise ones, and no bound for mixed ones.
  All references are exact; ``CME'' is the chemical master equation.  The last
  column is the basis used for the projection estimator
  (Section~\ref{sec:spectral}).%
}
\label{tab:systems}
\begin{ruledtabular}
\begin{tabular}{lrrllll}
System              & $N$ & $d$ & Type      & $\J$ vs $\I$         & Reference   & Basis \\
\colrule
Bernoulli           & 1 &  1 & Score-only & $\J = \I$             & Analytic    & Hermite 2 \\
Shifted normal      & 1 &  1 & Pathwise   & $\J \equiv 0$         & Analytic    & Hermite 2 \\
Univariate normal   & 2 &  1 & Score-only & $\J = \I$             & Analytic    & Hermite 2 \\
Bivariate normal    & 5 &  2 & Score-only & $\J = \I$             & Quadrature  & Hermite 2 \\
Gaussian mixture    & 5 &  1 & Mixed      & none                  & Quadrature  & RBF, $K=10$ \\
Bivariate mixture   & 7 &  2 & Mixed      & none                  & Quadrature  & RBF, $K=50$ \\
Sum of exponentials & 6 & 10 & Pathwise   & $\J \equiv 0$         & Analytic    & Linear \\
Gillespie binding   & 2 &  5 & Score-only & $\I \preceq \J$       & CME         & Hermite 2 \\
\end{tabular}
\end{ruledtabular}
\end{table*}

The eighth simulator in the suite is a reversible bimolecular binding reaction
\begin{align}
  \label{eq:binding}
  A + B \;\rightleftharpoons\; C ,
\end{align}
simulated exactly by the Gillespie algorithm~\cite{Gillespie1977} with propensities
\begin{align}
  \label{eq:propensities}
  a_{\mathrm{on}} = k_f\, n_A n_B ,
  \qquad
  a_{\mathrm{off}} = k_r\, n_C .
\end{align}
The system starts from $n_A(0) = n_B(0) = N_{\mathrm{mol}} = 10$ molecules and $n_C(0) = 0$, and the output $Z = \bigl(n_C(t_i)\bigr)$ is the vector of bound counts at five observation times.
We work in logarithmic parameters $\theta = (\log k_f, \log k_r)$, the natural chart for rate constants and the one in which the physically relevant space is all of $\mathbb{R}^2$.
This simulator is score-only, since the output is a deterministic readout of a discrete trajectory, and its trace score is given in Appendix~\ref{app:gillespie}.
For ten molecules, the state space is enumerable, so the master equation is tractable and supplies the exact metric and connection of both the output and the trace geometry that we use as the reference values.
We test the estimators in three parameter regimes of the Gillespie simulation, which differ in which parameters are identifiable.
In the \emph{fast} regime (rates $k_f = k_r = 2$ and observations at $t = 0.5,\dots,2.5$) every observation is effectively at equilibrium and only the equilibrium constant is identifiable.
In the \emph{slow} regime ($k_f = 0.1$, $k_r = 10^{-3}$, observations at $t = 0.05,\dots,0.25$) unbinding is rare, and the information about $k_r$ is concentrated on the few samples that reveal an unbinding event (Section~\ref{sec:rareevents}).
In the \emph{intermediate} regime ($k_f = k_r = 1$, observations at $t \in \{0.1, 0.3, 0.6, 1.0, 2.0\}$) the reaction equilibrates on the scale of the observation window, so both rates remain identifiable.

\subsection{Convergence to the exact answer}
\label{sec:valcapstone}
\label{sec:valtrace}

\begin{figure*}[t]
\centering
\includegraphics[width=\textwidth]{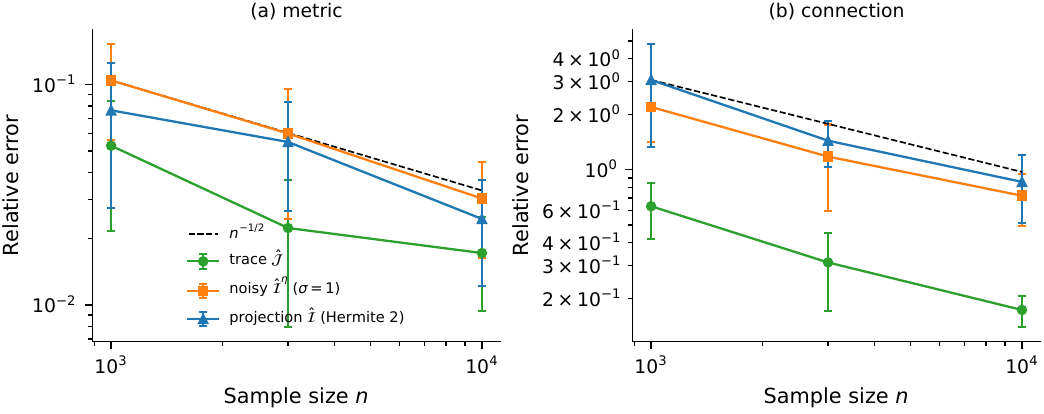}
\caption{%
  \textbf{Convergence rates.}  The three estimators on the same samples of the binding reaction in the
  intermediate regime, against exact references: trace information $\hat\J$, noisy information
  $\hat\I^\eta$ at $\sigma = 1$, and the projection $\hat\I$ with the Hermite
  basis of degree two.  Relative error of (a)~the metric and (b)~the $\alpha = 0$
  connection, mean and standard deviation over five seeds.  At $n = 10^4$ the
  metric errors are $1.7\%$, $3.0\%$ and $2.5\%$, the connection errors
  $17\%$, $72\%$ and $86\%$, and the noisy estimate is biased by $+2\%$ in its
  trace.%
}
\label{fig:threelevels}
\end{figure*}

Consider the binding reaction in the intermediate regime, whose results are given in Figure~\ref{fig:threelevels}.
All three estimators (the trace information, the noisy information at $\sigma = 1$, and the projection with the default basis) converge to their targets at a rate consistent with $n^{-1/2}$.
The trace information is an ordinary Monte Carlo average with no approximation, and exhibits the smallest error.
The noisy estimate adds the upward bias of importance sampling which is small at this noise level.
The projection adds a finite-sample bias (Appendix~\ref{app:bias}) on top of a truncation error from the choice of basis.
The connections also converge at the Monte Carlo rate once $n$ is large enough, but their baseline error is larger, as expected for third-order averages contracted three times with $M^{-1}D$.
Connection estimation therefore sets the sample budget for the geodesics of Section~\ref{sec:geodesics}.

The rest of the test suite gives the same picture.
At $n = 2 \times 10^5$ the estimated trace information and connection agree with the exact values in all three binding regimes, with no entry more than $2.6$ standard errors away.
For the pathwise simulators we confirm that the trace score and $\J$ vanish identically, and for the Bernoulli family, whose trace is its output, $\hat\J$ and its connection reproduce the analytic values.
The noisy estimate converges at the Monte Carlo rate wherever its importance weights are healthy (\SMref{sm:noisy}), and the projection wherever its basis spans the score (\SMref{sm:projsuite}).

\subsection{Collapse of importance sampling with small noise}
\label{sec:valnoisy}

\begin{figure*}[t]
\centering
\includegraphics[width=\textwidth]{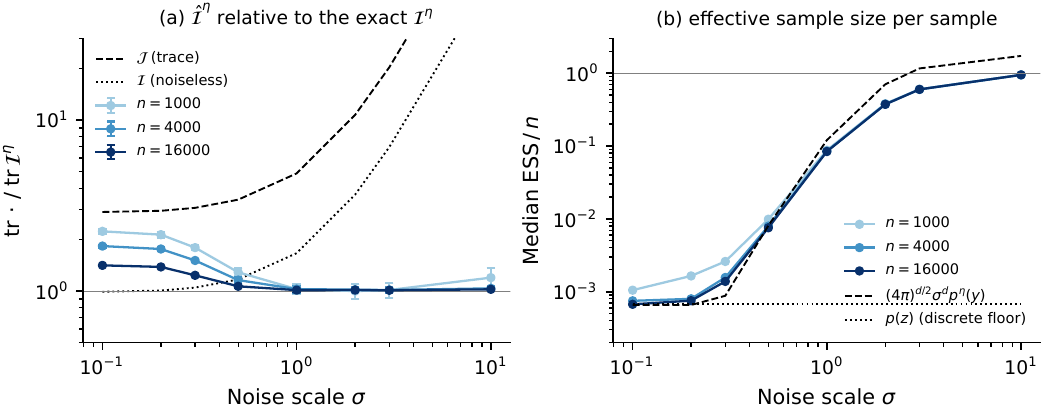}
\caption{%
  \textbf{Collapse of Importance Sampling.}
  Noisy data, binding reaction in the intermediate regime with Gaussian noise of scale $\sigma$ on each count.
  (a)~Trace of the importance-sampling estimate $\hat\I^\eta$ relative to the exact $\I^\eta$ (one means unbiased), mean and standard deviation over four seeds, for three sample sizes.
  Dashed and dotted curves show where the trace information $\J$ and the noiseless output information $\I$ lie on the same scale.
  (b)~Median effective sample size of the importance weights, per sample, which collapses the three sample sizes onto one curve.
  Dashed: the continuous law \eqref{eq:ESSscaling}, exact from the master equation, which holds where the output density is wide compared with $\sigma$ and exceeds the attainable $\mathrm{ESS}/n = 1$ where it is not.
  Dotted: the probability, $6.8 \times 10^{-4}$, that an independent trace reproduces the datum's integer output exactly; below $\sigma \approx 0.2$ the weights spread over the traces that share the datum's output instead of concentrating, and the effective sample size levels off at $n$ times that probability.
  The bias is upward, shrinks as $n$ grows, and becomes large once the effective sample size falls to single digits, as \eqref{eq:ISbias} predicts.%
}
\label{fig:noisy}
\end{figure*}

Section~\ref{sec:noisy} argued that the importance-sampling estimate errs upward, by the missing information scaled by the effective sample size \eqref{eq:ISbias}, and that it climbs toward $\J$ as the noise vanishes (Section~\ref{sec:noiselesslimit}).
The binding reaction tests both predictions, because $\J$ and the exact $\I^\eta$ at every noise scale $\sigma$ are available from the master equation (Fig.~\ref{fig:noisy}).
At large $\sigma$ the weights are healthy and the estimate is unbiased within sampling error.
As $\sigma$ decreases, the estimate leaves the exact value and moves toward $\J$ (panel a) as the effective sample size collapses (panel b).
Taking the dilution in \eqref{eq:ISbias} as the harmonic mean of the per-datum effective sample sizes, the predicted bias is an upper bound throughout and lies within $20\%$ of the measured bias wherever that bias is large enough to matter (\SMref{sm:noisy}, which also reports the whole test suite).

\subsection{The projection and choice of basis}
\label{sec:valprojection}
\label{sec:spectral}
\label{sec:basissize}

The projection estimator's error has three parts.
First is the Monte Carlo error shared by all estimators.
Next, it has a truncation deficit \eqref{eq:deficiency} that underestimates the information whenever the basis misses part of the score.
Finally, it exhibits a finite-sample bias of order $K/n$ that overestimates the information (Appendix~\ref{app:bias}).
Across the test suite the projection estimator converges at the Monte Carlo rate wherever the basis spans the score (\SMref{sm:projsuite}).
Ideally, one should choose the basis to contain the score, guided by the structure of the score rather than by the distribution of the data.
Our default is a \emph{global} basis: products of normalized probabilists' Hermite polynomials of total degree at most $k$ in output coordinates whitened by the sample mean and covariance.
This choice is well conditioned, and it is the basis for five of the eight systems in Table~\ref{tab:systems}.
Degree one polynomials give the linear basis of Section~\ref{sec:properties}, and we find that degree two suffices when the covariance also depends on the parameters.
Further increasing the degree can only increase $\hat\I$, so the change from one degree to the next is a check on completeness.
When the score is modal, as for the two mixtures, a \emph{modal} basis of radial basis functions placed where the data fall does better (\SMref{sm:basis}).
The two examples below show the bound tight and loose in turn.

\subsubsection{A sloppy spectrum}
\label{sec:sloppy}

\begin{figure}[t]
\centering
\includegraphics[width=0.85\columnwidth]{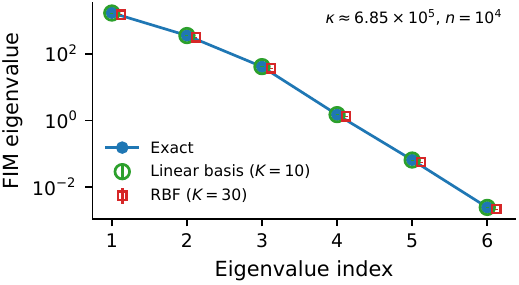}
\caption{%
  \textbf{Sloppy FIM spectrum.}
  Fisher-information eigenvalues of the sum-of-exponentials model.  Filled
  circles: exact.  Open circles: estimates with the linear basis, which spans the
  score; open squares: radial basis functions, $K = 30$.  Both at $n = 10^4$, mean
  and standard deviation over five seeds.  The linear basis recovers the six
  decades to within $1.4\%$; the radial basis lies below every eigenvalue, as the
  lower bound \eqref{eq:lowerbound} requires.%
}
\label{fig:eigenvalues}
\end{figure}

The sum-of-exponentials model has an analytically known Fisher information whose eigenvalues span six decades, $\kappa \approx 6.85 \times 10^5$.
Its score is linear in the output, so the linear basis spans it.
Figure~\ref{fig:eigenvalues} shows that at $n = 10^4$ the linear basis recovers all six eigenvalues to within $1.4\%$ (the five smallest to within $0.7\%$).
The same samples projected onto thirty radial basis functions underestimate them by $10$--$13\%$.

\subsubsection{Rare events and problem-specific features}
\label{sec:rareevents}

In the slow regime of the Gillespie simulator, the unbinding rate of about $10^{-3}$ is observed over a window of $0.25$, so only about one trajectory in four thousand contains an unbinding event.
The score for $k_r$ is correspondingly concentrated: in these parameters $\ell_r = N_r/k_r - \int n\,dt$, so the output score is about $-0.25$ on almost every output and about $1/k_r = 10^3$ on the rare outputs that contained an unbinding event.
Consequently, the information $\I_{rr}$ lives entirely on that spike, and neither our default nor modal bases capture it well.
With the default basis the error stays at $60\%$ for every $n$ (Table~\ref{tab:stoich}; \SMref{sm:projsuite}).
Because the failure is a truncation deficit, the estimate lies below the truth.

However, the structure of the score suggests a bespoke basis.
In logarithmic parameters the trace score of a reaction is its count minus its integrated propensity, so the output score $s_r = \langle N_r - \Phi_r \mid Z \rangle$ is an expected reaction count given the data.
Stoichiometry bounds the counts from the observed increments $\Delta_i = z_i - z_{i-1}$: at least $\max(0, -\Delta_i)$ unbindings occurred in the $i$th interval.
Appending these five \emph{stoichiometric features} to the default basis makes the population projection exact (Table~\ref{tab:stoich}).

The remaining difficulty is sampling: at $n = 10^4$ only a few trajectories contain an unbinding, and the error is $36\%$; at $n = 10^5$ it is $19\%$, with large scatter between seeds.
Rare-event information requires $n \gg 1/p$, where $p$ is the probability of the event, or a sampling scheme that makes the event common.
Features not aimed at the rare event do not help: adding the analogous binding bounds leaves the population projection unchanged and roughly doubles the finite-sample error.
For a general reaction network the same construction applies through the stoichiometric matrix: the minimal reaction counts consistent with the observed increments are features aimed directly at the score.

\begin{table}[t]
\centering
\caption{%
  \textbf{Basis capturing rare events.}
  Slow binding regime: population projection of the exact score onto three
  bases, by exact enumeration of all $11^5$ outputs.  H2 is the Hermite basis of
  degree two; ``unbind.'' adds the five minimal-unbinding features
  $\max(0, -\Delta_i)$, ``bind.'' the five binding bounds $\max(0, \Delta_i)$.
  The unbinding features recover the direction the default basis misses.%
}
\label{tab:stoich}
\begin{ruledtabular}
\begin{tabular}{lrcc}
Basis              & $K$ & Rel.\ error        & $\lambda(\I_V)$ \\
\colrule
H2                 & 20 & $0.60$              & $201.6,\ 0.30$ \\
H2 + unbind.       & 25 & $< 5\times10^{-5}$ & $201.7,\ 152.9$ \\
H2 + unbind.\ + bind. & 30 & $< 5\times10^{-5}$ & $201.7,\ 152.9$ \\
\colrule
Exact              &    &                    & $201.7,\ 152.9$ \\
\end{tabular}
\end{ruledtabular}
\end{table}

\section{Manifold boundaries of a stochastic reaction network}
\label{sec:geodesics}

Section~\ref{sec:validation} established that each estimator converges at a fixed parameter point, on problems whose answer was known in advance.
MBAM walks through parameter space along geodesics, and this section does so on the binding reaction.
We first show from exact references that the boundaries of the output manifold are not those of the trace manifold, and then that geodesics estimated from samples find the boundaries of the output manifold.

\subsection{Model and limits}
\label{sec:gillespiesetup}

We use the binding reaction of Section~\ref{sec:testsuite} with the observation times of its intermediate regime, $t_i \in \{0.1, 0.3, 0.6, 1.0, 2.0\}$, and move away from that regime's rates $\theta_0 = (0,0)$ through parameter space.
As before, the master equation supplies exact references throughout.

Before calculating the geometry of the stochastic simulator, consider a deterministic analysis of \eqref{eq:binding}.
It suggests three limits:
\begin{itemize}[leftmargin=*]
\item \emph{Fast equilibrium}, $k_f, k_r \to \infty$ with
  $K_{\mathrm{eq}} = k_r/k_f$ fixed.  The reaction equilibrates faster than the
  observation window and only the equilibrium constant is identifiable.  In the
  $(\log k_f, \log k_r)$ plane this is the diagonal direction.
\item \emph{Irreversible binding}, $k_r \to 0$.  Unbinding is negligible on
  the observation timescale and only $k_f$ is identifiable.
\item \emph{Inhibited binding}, $k_f \to 0$.  Because $n_C(0) = 0$, no complex
  ever forms, the observable is identically zero, and \emph{both} parameters
  become unidentifiable at once.  This is not an edge of the manifold but a
  \emph{corner}, and geodesics should be repelled from it rather than attracted
  to it.
\end{itemize}

\subsection{The boundary structure of the trace and output geometries}
\label{sec:boundarystructure}

The simulator is score-only, so the output is a coarse-graining of the trace (Section~\ref{sec:threeinfos}), and the general inclusion \eqref{eq:boundaryinclusion} gives $\partial\mathcal{M}_\J \subseteq \partial\mathcal{M}_\I$.
For the binding reaction this inclusion is strict: the output geometry has manifold boundaries that the trace geometry lacks.
To demonstrate this, we follow three rays (not geodesics) from the origin, one toward each limit, and compute the exact Fisher length along each in both geometries.

Toward irreversible binding and toward the corner, both lengths converge to finite values.
These limits are boundaries of the trace manifold, and by inclusion they are boundaries of the output geometry too, so they are reduced models even at the resolution of the full trace.
Along both rays the generalized eigenvalue of the pencil \eqref{eq:pencil} settles at an order-one value ($0.26$ and $0.43$ respectively), indicating that the output retains a fixed fraction of the trace information all the way to the limit.

\begin{figure*}[t]
\centering
\includegraphics[width=\textwidth]{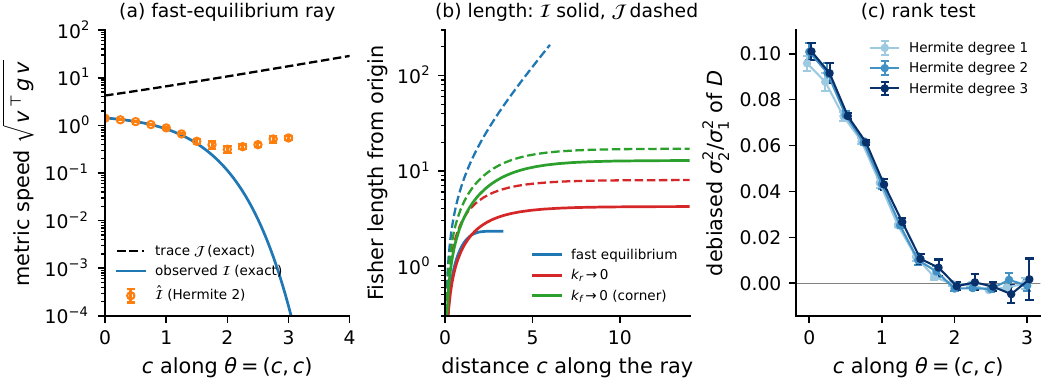}
\caption{%
  \textbf{Fisher Geometry for different resolutions.}
  (a)~Metric speed along the
  fast-equilibrium ray $\theta = (c,c)$: the trace information grows with the
  rate scale while the output information collapses; open circles are the
  estimate with the default basis ($n = 2\times10^4$, four seeds), which follows
  the exact curve until it reaches its finite-sample floor.  (b)~Exact Fisher
  length from the origin along the three rays, output (solid) and trace
  (dashed).  Every length converges except the trace length toward fast
  equilibrium.  (c)~Rank test on the sensitivity matrix along the
  fast-equilibrium ray (Section~\ref{sec:boundaryconfirm}; Table~\ref{SM-tab:rankstability}): the debiased ratio
  of its squared singular values, for Hermite bases of degree one to three.%
}
\label{fig:boundarystructure}
\end{figure*}

However, moving toward fast equilibrium the two geometries are qualitatively different (Fig.~\ref{fig:boundarystructure}).
Consider the ray $\theta(c) = (c, c)$, the straight diagonal line through parameter space, with tangent $v = (1, 1)$.
The trace information grows with the rate scale, because in logarithmic rates $\J$ is diagonal and each of its entries is an expected number of firings (Appendix~\ref{app:gillespie}): $v^\top\J v$ rises from $18$ at the origin to $6\times10^3$ at $c = 6$, growing without bound with increasing $c$.
On the other hand, the output information collapses ($v^\top\I v$ falls from $2.05$ to $10^{-8}$ by $c = 3$), so the pencil eigenvalue in the diagonal direction falls from $0.074$ to $7\times10^{-11}$ over the same interval.
The output length asymptotes to about $2.32$.

The interpretation of this geometry is that coarsening destroys the information about equilibration dynamics.
At the resolution of the trace, which contains every binding and unbinding event, faster rates only mean more events to count, leading to ever-increasing information content.
At the resolution of the bound counts at five times, the individual rates become invisible once equilibration outpaces the first observation time, and the manifold ends.
Whether the equilibrium approximation is good therefore depends on the resolution: its error, measured as information distance, is finite at the resolution of counts and infinite at the resolution of events.

\begin{figure*}[t]
\centering
\begin{tikzpicture}[every node/.style={font=\footnotesize}]
  \node[anchor=west, font=\small] at (-0.1,2.0) {(a) parameters};
  \draw[gray!60, -{Stealth[length=3pt]}] (0,-1.5) -- (2.9,-1.5) node[below left, text=black] {$\log k_f$};
  \draw[gray!60, -{Stealth[length=3pt]}] (1.4,-2.9) -- (1.4,0.1) node[below left, text=black] {$\log k_r$};
  \draw[gray!40, densely dashed] (0.1,-2.8) -- (2.7,-0.2);
  \draw[pth, line width=0.9pt, -{Stealth[length=4pt]}] (1.4,-1.5) -- (2.6,-0.3);
  \node at (1.4,-1.5) {$\star$};
  \node[pth, right] at (1.95,-1.05) {$\theta = (c,c)$};
  \node[fe, font=\scriptsize] at (2.45,0.15) {fast eq.};
  \node[ir, font=\scriptsize] at (1.4,-3.15) {$k_r \to 0$};
  \node[anchor=west, font=\small] at (3.4,2.0) {(b) coarse-graining the run creates boundaries};
  \node[text=gray] at (3.85,1.5) {resolution};
  \node[text=gray] at (7.3,1.5) {geometry};
  \node[text=gray] at (10.7,1.5) {boundary complex};
  \node[hn] (rw) at (3.85,0.05) {$\omega$};
  \node[font=\scriptsize, anchor=north, inner sep=1pt] at (rw.south) {events};
  \node[hn] (rz) at (3.85,-3.05) {$Z$};
  \node[font=\scriptsize, anchor=north, inner sep=1pt] at (rz.south) {counts};
  \draw[hl] (3.85,-0.45) -- (rz);
  \node[font=\scriptsize, text=gray, rotate=90] at (3.6,-1.55) {coarse-grain};
  \begin{scope}[shift={(5.6,0)}, scale=0.78] \cartoontrace \end{scope}
  \begin{scope}[shift={(10.2,-0.8)}, x=0.85cm, y=0.8cm, name prefix=ft-] \hassecomplex{1}
    \node[font=\scriptsize, text=gray!60, anchor=south east, inner sep=1pt] at (ft-fe.north west) {$\infty$};
    \node[font=\scriptsize, ir, anchor=west] at (ft-ir.east) {$8.00$};
    \node[font=\scriptsize, anchor=east] at (ft-z0.west) {$17.0$};
  \end{scope}
  \begin{scope}[shift={(5.6,-3.05)}, scale=0.78] \cartoonoutput \end{scope}
  \begin{scope}[shift={(10.2,-3.85)}, x=0.85cm, y=0.8cm, name prefix=fo-] \hassecomplex{0}
    \node[font=\scriptsize, fe, anchor=south east, inner sep=1pt] at (fo-fe.north west) {$2.32$};
    \node[font=\scriptsize, ir, anchor=west] at (fo-ir.east) {$4.21$};
    \node[font=\scriptsize, anchor=east] at (fo-z0.west) {$12.8$};
  \end{scope}
  \node[anchor=west, font=\small] at (12.95,2.0) {(c) Fisher length};
  \node[anchor=north west, inner sep=0pt] at (12.9,1.5) {\includegraphics{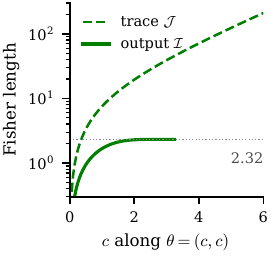}};
\end{tikzpicture}
\caption{%
  \textbf{Boundary complex depends on resolution.}
  Coarse-graining a run creates manifold boundaries in the stochastic binding
  reaction $A + B \rightleftharpoons C$.
  (a)~Parameter space, with the origin $\theta_0$ ($\star$) and the path
  $\theta = (c,c)$ toward fast equilibrium (green).
  (b)~Left: two resolutions of a run, every reaction event (the trace $\omega$)
  and the bound counts at five times (the output $Z$), the second a
  coarse-graining of the first.
  Middle: cartoons of the model manifold at each resolution, with the image of
  the path in (a).
  Right: Hasse diagrams of the boundary complexes, the faces of each manifold
  ordered by inclusion, labelled by the parameter that survives on each, with the
  exact Fisher length from $\theta_0$ along the rays of
  Fig.~\ref{fig:boundarystructure}(b) beside each face.
  Coarse-graining adds the fast-equilibrium edge and the corner
  $Z \equiv N_{\mathrm{mol}}$ (gray in the upper diagram), so the image of the
  path ends at a boundary in the output geometry and runs to infinity in the
  trace geometry.
  The corner $Z \equiv N_{\mathrm{mol}}$ is identified from the reduced models
  at the fast ends of the two edges rather than from a computed path.
  (c)~Exact Fisher length of the path in the two geometries: the output length
  converges to $2.32$ at the fast-equilibrium boundary, and the trace length grows
  without bound. The output curve ends where $\I$ falls below the precision of the
  master-equation reference.%
}
\label{fig:complex}
\end{figure*}
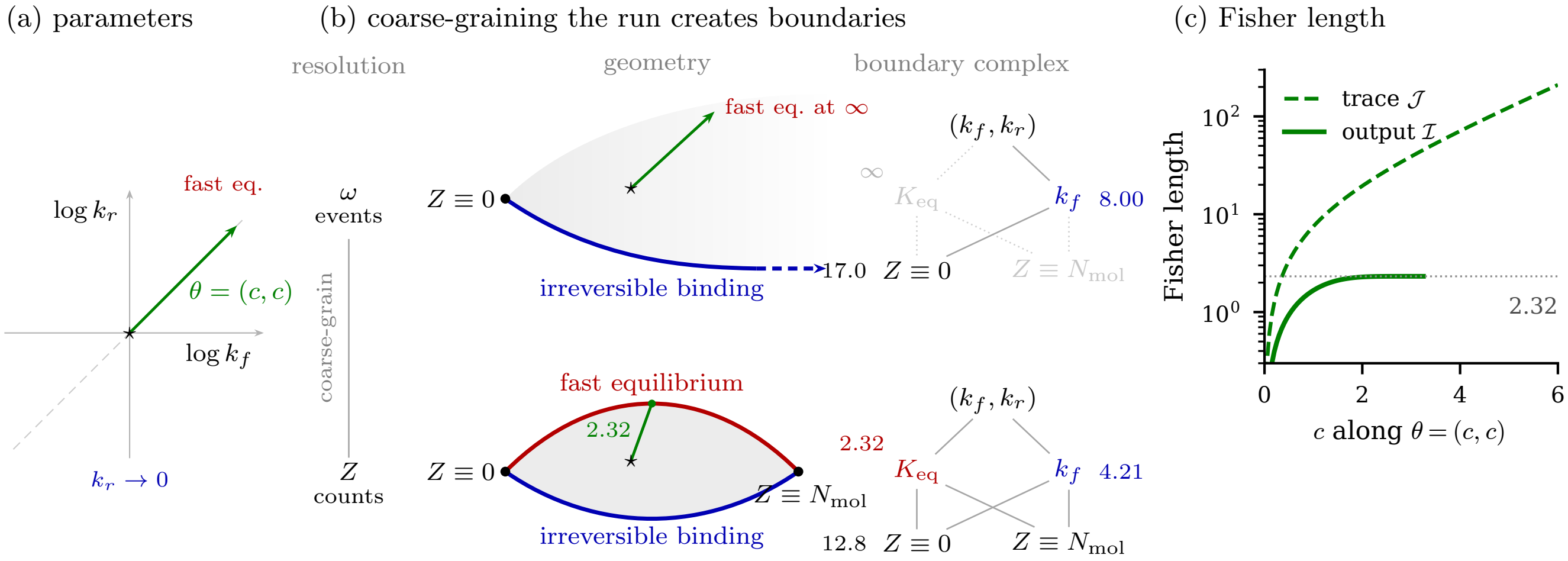

Figure~\ref{fig:complex} illustrates what these results imply for the boundary complex of each geometry.
In the output geometry the two edges, fast equilibrium and irreversible binding, meet at two corners: the trivial model in which no complex forms ($Z \equiv 0$), and the one in which every molecule binds at once and stays bound ($Z \equiv N_{\mathrm{mol}}$).
The second corner lies at the fast end of both edges ($K_{\mathrm{eq}} \to 0$ on one, $k_f \to \infty$ on the other).
The expected number of binding events stays near $N_{\mathrm{mol}}$ as binding becomes instantaneous, so the trace metric does not decay and the trace length to that corner is infinite.
The trace complex therefore keeps the irreversible edge and the corner $Z \equiv 0$ and loses the fast-equilibrium edge and the corner $Z \equiv N_{\mathrm{mol}}$.
It is a subcomplex of the output complex, as \eqref{eq:boundaryinclusion} requires, and the coarse-graining from events to counts creates one edge and one corner.

\subsection{Geodesics from samples}
\label{sec:geointegration}
\label{sec:georesults}

The preceding analysis was enabled by knowing the expected boundary structure \emph{a priori} from the deterministic analysis.
In general, boundaries are inferred from the behavior of geodesics, as we now demonstrate.
We integrate geodesics from $\theta_0 = (0,0)$ in eight initial directions $45^\circ$ apart.
We re-estimate the metric \eqref{eq:galerkinfim} and the connection \eqref{eq:connection} at $\alpha = 0$ from fresh samples at every step with the default Hermite basis ($n = 5000$ per step), using the directional contractions of Section~\ref{sec:connections}.
For comparison we integrate the same equations, with the same integrator, using the exact metric and connection; \SMref{sm:geodesics} gives the integration settings.

\begin{figure}[t]
\centering
\includegraphics[width=\columnwidth]{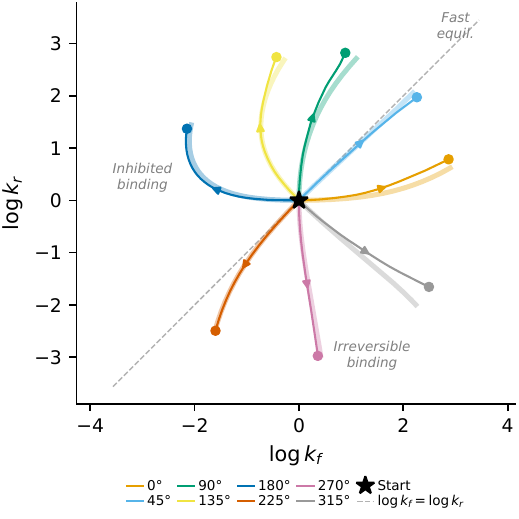}
\caption{%
  \textbf{Geodesics on the statistical manifold} of the binding reaction in the
  $(\log k_f, \log k_r)$ plane, from the star at $\theta_0 = (0,0)$ in eight
  initial directions.  Thin lines: estimated with the default basis
  ($n = 5000$ per step).  Wide pale lines: exact geodesics from the master
  equation, same integrator.  The dashed diagonal is the fast-equilibrium
  direction.  Trajectories launched downward run to irreversible binding
  ($k_r \to 0$); those launched right and upward bend toward the diagonal;
  those launched toward inhibited binding turn away from it.%
}
\label{fig:geodesics}
\end{figure}

Figure~\ref{fig:geodesics} shows all eight trajectories; the estimated and exact geodesics agree closely, staying within $0.43$ of each other everywhere along a path.
Six of the eight initial directions fall into two groups, one for each edge of the manifold.
Those launched at $225^\circ$, $270^\circ$ and $315^\circ$ descend toward irreversible binding, $\log k_r \to -\infty$.
Those launched at $0^\circ$, $45^\circ$ and $90^\circ$ bend toward the diagonal: the $45^\circ$ trajectory stays near it, while the $0^\circ$ and $90^\circ$ trajectories, launched along a single rate constant, curve toward it from either side.
This is the fast-equilibrium boundary, on which only $K_{\mathrm{eq}}$ survives.
Along the exact $45^\circ$ geodesic the accumulated Fisher length is $2.48$, comparable to the distance to the fast-equilibrium limit along the diagonal ray.

The trajectories launched at $135^\circ$ and $180^\circ$ head initially toward the inhibited-binding corner and turn away from it.
This is the correct behavior at a corner, because generic initial directions meet edges of the model manifold.
Each of the two boundaries the geodesics find is the first step of an MBAM reduction: evaluating $k_r \to 0$, or $k_f, k_r \to \infty$ at fixed $K_{\mathrm{eq}}$, analytically yields a one-parameter model.

\label{sec:boundaryconfirm}
The geodesics identify boundaries by their asymptotic behavior, but a boundary can also be confirmed from samples directly.
By the rank identity of Section~\ref{sec:properties} a boundary is a rank drop of the sensitivity matrix $D$.
A rank drop in $D$ can be detected without forming $M$, and a drop that persists as the basis set is enriched belongs to the model rather than an artifact of the moments.
Along the fast-equilibrium ray the debiased ratio of the squared singular values of $D$ falls from $0.10$ at the origin to zero within sampling error from $c \approx 2$, identically at Hermite degrees one, two and three, and the near-null singular vector rotates into the diagonal as expected (Fig.~\ref{fig:boundarystructure}c; \SMref{sm:geodesics}).

Measuring the distance to a boundary is harder than detecting it, because it needs the metric itself.
Along the diagonal ray, the estimated metric follows the exact one to within about ten percent out to $c \approx 1.25$.
Beyond this point it flattens onto a floor of $0.1$--$0.3$ (set by the finite-sample bias) while the exact value continues to fall (Fig.~\ref{fig:boundarystructure}a), so the distance to the boundary is overestimated.
Since no estimator is both unbiased for $\hat\I$ and positive semidefinite almost surely (Appendix~\ref{app:bias}), an accurate estimate of distance needs many more samples than the rank test does.

\subsection{The cost of approaching a boundary}
\label{sec:cost}

The missing information that creates the fast-equilibrium boundary also sets the compuational cost of estimating the geometry near it.
The sensitivities are Monte Carlo averages $\hat D_a = \Ew{\tphi\,\ell_a}$ whose noise is set by $\mathrm{Var}(\tphi)\,\J_{aa}/n$, while the signal is $D \sim \sqrt{\I\,\mathrm{Var}(\tphi)}$, so the signal-to-noise ratio of any FIM estimate built this way is
\begin{align}
  \label{eq:snr}
  \mathrm{SNR} \sim \sqrt{n\,\I/\J},
  \qquad\text{whence}\qquad
  n \gtrsim \J/\I .
\end{align}
Resolved by direction, $\I/\J$ is the Rayleigh quotient of the pencil \eqref{eq:pencil}, so the convergence requirement is $n \gtrsim \lambda_{\min}^{-1}$, set by the least informative direction of the pencil.
That direction, the one the coarsening has emptied, is the one to which the geodesic is attracted, so the estimator is most expensive where it is most needed.
The criterion is optimistic, by about an order of magnitude in $n$ along the fast-equilibrium ray (\SMref{sm:geodesics}).

For a reaction network the same matrix also measures the cost of individual traces.
By \eqref{eq:tracediag}, $\J_{rr} = \Ew{\Phi_r}$ is the expected number of firings of reaction $r$, so $\mathrm{tr}(\J)$ is the expected number of events the simulator generates per trace, i.e., its running cost.
The work needed to estimate the geometry to fixed precision therefore scales as $\mathrm{tr}(\J) \times \J/\I$.
Along the fast-equilibrium ray (Section~\ref{sec:boundarystructure}) the trace information grows as $e^{c}$, while the output information falls doubly exponentially, $v^\top\I v \sim \exp(-\alpha e^{c})$ with $\alpha \approx 0.9$, because the departure from equilibrium at the first observation decays at a rate that itself grows like $e^c$.
The ratio $\J/\I$ rises from $9$ at the origin to $10^4$ at $c = 2$ and $10^{10}$ at $c = 3$.
The Fisher distance to the boundary is finite, but the cost of measuring it is not.

Sloppiness and simulation cost are thus two manifestations of the same phenomenon.
A fast reversible pair fires incessantly, which makes $\J$ and the simulation cost large, and it changes the observable only through its equilibrium constant, which makes $\I$ small along the overall rate scale.
Taking the limit that MBAM identifies removes the events that generated the missing information, so the reduction saves computation as well as parameters.
The reduced simulator is the standard slow-scale stochastic simulation algorithm~\cite{Cao2005}, which replaces the fast pair by its stationary law, a law that depends on the fast rates only through their ratio; Refs.~\cite{Haseltine2002,EWeinan2005} describe related fast--slow schemes.

This accounting covers fast boundaries only, where the missing information is the firing count itself.
The irreversible limit $k_r \to 0$ and the inhibited-binding corner also reduce the model.
Reactions that fire rarely are cheap to simulate, but their information is expensive to estimate.
That cost is a rare-event sampling problem (Section~\ref{sec:rareevents}), which neither $\mathrm{tr}(\J)$ nor $\J/\I$ reports, since both are second moments.

\section{Discussion}
\label{sec:discussion}

We have presented a method for computing the Fisher information of a stochastic simulator whose output likelihood is intractable, together with the connections that geodesics require.
It needs only quantities the simulator already produces on each run, and it works at three resolutions of a run: the trace information exactly, the information of noisy data by importance sampling on a single forward ensemble, and the output information by projecting the score onto a basis of observables, which gives a lower bound that increases as the basis grows.
On eight simulators with exact references the estimators converge to their targets with errors of the size and sign the theory predicts (Section~\ref{sec:validation}), and on a reaction network the estimated metric and connection are accurate enough for geodesics integrated from samples to find the boundaries of the output manifold (Section~\ref{sec:geodesics}).

Computing the information at more than one resolution also shows how the geometry of a model depends on the resolution at which a run is recorded.
Coarse-graining can create manifold boundaries but never remove one, a direct consequence of the classical ordering of Fisher informations, and on the reaction network it creates the fast-equilibrium boundary (Section~\ref{sec:boundarystructure}).
This sharpens the usual reading of emergent simplicity: coarse-graining changes the adequacy of a reduced model as well as the hierarchy of parameter importance.
The same missing information that creates a boundary also sets the cost of identifying it (Section~\ref{sec:cost}).

\subsection{Relation to prior work}
\label{sec:priorwork}

The likelihood-ratio identity underlying \eqref{eq:reinforce} is the basis of policy-gradient methods~\cite{Williams1992}, of likelihood-ratio gradient estimation in discrete-event simulation~\cite{Glynn1990}, and of weak-derivative methods~\cite{Pflug1996}; Ref.~\cite{Mohamed2020} gives a unifying account.
Score-function and coupled finite-difference estimators have long been used for sensitivity analysis of continuous-time Markov chains~\cite{Plyasunov2007,Rathinam2010}. Automatic differentiation through discrete randomness now makes such derivatives composable~\cite{Arya2022}, and a relaxed gradient computed alongside an exact forward simulation has been used to optimize stochastic kinetic models~\cite{Mottes2026}.
This literature computes gradients of scalar objectives; we use the same identity to build a metric and a connection, and from them the global boundary structure of the manifold.

Two established routes reach some stochastic models, with requirements and costs that differ from ours.
For a Markov jump process with an enumerable state space, finite state projection truncates the chemical master equation and integrates it~\cite{Munsky2006}, the Fisher information follows by differentiating the resulting likelihood~\cite{Fox2019}, and the linear noise approximation gives an approximate version~\cite{Komorowski2011}.
Master-equation methods scale with the size of the state space, roughly $m^S$ for $S$ species at copy number $m$, while the present method scales with trajectory length and sample count, so the two partition the problem space.
When the output is recorded through independent noise, Fisher's identity turns the score of the data into a conditional expectation over histories, and sequential Monte Carlo~\cite{Poyiadjis2011}, uniformization~\cite{Rao2013}, and particle MCMC~\cite{Golightly2011} sample that conditional law.
Conditional sampling returns the score for a realized dataset, but assembling the expected information requires a conditioning run for each of many synthetic datasets, and its variance grows with the observation horizon, the regime in which the marginalization discards the most.
The projection conditions on nothing, so its cost is set by the sample count alone.

Simulation-based inference~\cite{Cranmer2020} confronts the same intractable pushforward, and the observation that simulators can yield score information about their own latent structure~\cite{Brehmer2020} is particularly close to ours.

The closest computation of an output Fisher information is that of Naumann-Woleske~\cite{NaumannWoleske2026}, who estimates the output density of Kirman's ant model by kernel density estimation, differentiates its logarithm by finite differences, and recovers the analytical eigenvectors at modest simulation budgets and the eigenvalues at larger ones.
That approach treats the simulator as a black box and needs neither trace scores nor derivatives, at a cost that grows with the dimension of the output.
A Gaussian kernel of bandwidth $h$ convolves the output with Gaussian noise of that width on the scale where the kernel is applied, so at fixed $h$ the estimate converges to the data information $\I^\eta$ of Section~\ref{sec:noisy} for that noise rather than to $\I$.
The smoothing bias that more data does not remove is then the inequality $\I^\eta \preceq \I$, and the inflation at small $h$ has the same origin as the bias \eqref{eq:ISbias}, since few samples carry appreciable kernel weight in the tails.

The projection is one choice of function class for the regression defined by \eqref{eq:weakderivative}; neural-network regression of the trace score onto the output~\cite{Brehmer2020} is another, and for reparameterizable simulators the transport route of Appendix~\ref{app:alternatives} recovers the score pointwise.
The linear class has the advantages of a closed-form solution, the certified bound \eqref{eq:lowerbound}, and an analyzable bias (Appendix~\ref{app:bias}).
The disadvantage of the linear class is the classical one of Galerkin methods: the answer is only as good as the basis.

That the Fisher geometry depends on the resolution is not new.
The deterministic information $J^\top \Sigma^{-1} J$ used throughout the sloppy-model literature is itself the large-noise limit of the data information (Appendix~\ref{app:largenoise}), the regime in which measurement noise swamps the intrinsic fluctuations of the model; the estimators here reach the regime in which it does not.
Machta \emph{et al.}~\cite{Machta2013} showed that the Fisher spectrum of an Ising model acquires a hierarchy as spins are decimated; their coarse-grained metric, the full metric less the expected conditional covariance of the sufficient statistics given the retained spins, is the decomposition \eqref{eq:tracebound} for an exponential family, computed there by resampling the discarded spins.
What is new here is that the decomposition changes the topology of the manifold, not only its spectrum, and that it can be computed for a simulator whose conditional law cannot be sampled.
Pantazis \emph{et al.}~\cite{Pantazis2013} define a pathwise Fisher information for reaction networks that is the stationary-rate form of \eqref{eq:tracediag}, and goal-oriented divergences~\cite{Dupuis2015} bound observable sensitivities by path-space quantities, an inequality in the direction of $\I \preceq \J$.
We extend the trace information to arbitrary simulators, add its connections, and relate it quantitatively to the output information through \eqref{eq:tracebound}, \eqref{eq:pencil} and \eqref{eq:boundaryinclusion}.
Quinn \emph{et al.}~\cite{Quinn2019} visualize model manifolds from pairwise intensive distances, a replica limit of the Bhattacharyya distance whose infinitesimal form is the Fisher metric; for a simulator those distances are as inaccessible as the density, and the estimators here supply their infinitesimal version.
We are not aware of earlier work that computes the connections or the boundary structure of a manifold of simulator outputs.

\subsection{Limitations}
\label{sec:limitations}

The method requires that each random decision have a computable $\theta$-dependent log-probability.
This excludes simulators whose randomness is not explicitly parameterized, such as those treating a fixed pseudo-random seed as deterministic, and cases where the score is undefined on measure-zero events.
Likelihood-ratio variance grows with trajectory length, so long horizons remain difficult; centering \eqref{eq:centered} is the cheapest mitigation, and control variates or importance sampling on the trace are natural next steps.
The noisy estimator costs $\bigO(n^2)$ evaluations of the emission density and is biased upward, toward $\J$, as the noise shrinks, so it should be reported with its effective sample size (Section~\ref{sec:noiselesslimit}).
The projection is only as good as its basis, and its deficit need not fall on the sloppiest direction (Sections~\ref{sec:rareevents} and~\ref{sec:sloppy}); polynomial bases also grow combinatorially with output dimension.
Fisher distances to a boundary are overestimated even where the boundary is detected cleanly (Section~\ref{sec:boundaryconfirm}).
The reaction network has two parameters, so it exhibits boundary structure but not an extended sloppy spectrum, which we demonstrate separately on the sum of exponentials (Section~\ref{sec:sloppy}).

\subsection{Outlook}
\label{sec:outlook}

The method applies to any model defined by a sampler whose random decisions have computable, parameter-dependent log-probabilities, and that class covers much of computational science.
Hierarchical Bayesian and other latent-variable models~\cite{Gelman2013} are the closest case.
Their latent variables play the role of the trace, with a known joint density, and the marginal likelihood of the hyperparameters is the intractable pushforward; the projection then measures which combinations of hyperparameters the observed level can resolve, and the trace information is the complete-data information of the missing-information principle.
Stochastic differential equations, used throughout finance, neuroscience, ecology, and climate modeling, become simulators of this kind once discretized~\cite{KloedenPlaten1992}, since each Euler--Maruyama increment is a Gaussian draw whose mean and variance depend on the parameters.
A finely sampled path nearly determines its diffusion coefficient, so the trace information for that parameter grows without bound as the time step shrinks, and with it the cost of the estimate (Section~\ref{sec:cost}); writing each increment as a deterministic function of a standard normal draw moves the parameter into the readout, makes the simulator pathwise in it, and avoids that cost.
Monte Carlo radiation and particle transport~\cite{LuxKoblinger1991} samples free paths, collisions, and scattering angles from laws set by material cross sections, and its detector tallies are the output; the FIM of those tallies would identify which combinations of cross sections and material parameters a measurement constrains.
Kinetic Monte Carlo in materials science~\cite{Voter2007}, individual-based models in ecology and epidemiology~\cite{GrimmRailsback2005,Ferguson2005}, coalescent simulators in population genetics~\cite{Kingman1982,Hudson2002}, and event generators in particle physics~\cite{Buckley2011} have the same structure.
In each case the practical requirement is a simulator instrumented to report the log-probability of each decision, and for legacy codes that may be a larger obstacle than the estimation itself.

Generative models in machine learning are also samplers of this kind.
The reverse chain of a diffusion model~\cite{Ho2020} is a trace of Gaussian decisions with known log-probabilities and an intractable image density, a variational autoencoder is a latent-variable model~\cite{Kingma2014}, and a language model whose output is a coarse feature of the generated text, such as an extracted answer or a classifier's label, is score-only in exactly the sense of the binding reaction.
Their parameter counts put the full metric out of reach, but the geometry of a few interpretable controls, such as sampling temperature or guidance strength, is within it now.
Extending the analysis to the full weight-space of generative neural networks would require further methodological extension.
Every estimator enters the geometry through products with a direction, and none of them needs an $N \times N$ matrix to be formed.
The directional sensitivity $D v$ needs only the directional derivatives $Z_v$ and $\ell_v$, which forward-mode automatic differentiation supplies alongside a run, and $D^\top u$ is the gradient of the single scalar average $\langle u^\top \tphi \rangle$, which reverse mode supplies at comparable cost.
The products $\Ihat\, v = D^\top M^{-1} D\, v$ and $\J v = \Ew{\ell\, \ell_v}$ therefore cost about one score evaluation per sample, as Hessian-vector products do in optimization~\cite{Pearlmutter1994,Martens2010}.
Krylov methods built on these products would return the stiffest and sloppiest directions without the full spectrum and solve for the geodesic acceleration of \eqref{eq:geodesic} by conjugate gradients, and randomized trace estimators~\cite{Hutchinson1989} would give volumes such as $\log\det\Ihat$.
The connection already enters only through its contraction along the velocity (Section~\ref{sec:connections}), so geodesic integration would inherit the same scaling, bringing models with many parameters, including the generative models above, within reach.

The other most valuable future extension is likely an adaptive basis.
Because the trace score is observed on every sample and the output score is its conditional average \eqref{eq:marginalization}, the residual $\ell_a - \hat s_a(Z)$ is observable, and candidate functions can be ranked by how much of it they explain; monotonicity (Section~\ref{sec:properties}) guarantees that each addition can only increase the recovered information.
The stoichiometric features of Section~\ref{sec:rareevents} are what such a scheme should find on its own.
The geometry also depends on the molecule number: the exact distance to fast equilibrium is $2.32$ at $N_{\mathrm{mol}} = 10$ and $1.18$ at $N_{\mathrm{mol}} = 100$.
Mapping how it changes with molecule number, and where fluctuations begin to alter the manifold rather than merely add estimator noise, would require a systematic sweep that we have not attempted; the system-size expansion~\cite{VanKampen1992,Gardiner2009} would frame that crossover.

Beyond model reduction, a Fisher information computed from simulation opens natural-gradient optimization~\cite{Amari1998}, Fisher--Rao distances, and information-based experimental design~\cite{Chaloner1995} to simulator-defined models.
Approximate Bayesian computation~\cite{Beaumont2002} approximates the posterior by keeping parameter values whose simulated summary statistics fall close to the observed ones, and choosing those summaries is its main difficulty~\cite{Fearnhead2012}.
Taking the summaries as the basis, $\Ihat_K$ is the Fisher information they retain, and comparing it with $\Ihat$ for a richer basis measures what they discard, direction by direction.
The projected score $\Pi_V s$ compresses the $K$ summaries to $N$ statistics that keep all of $\Ihat_K$, a finite-basis, likelihood-free version of score compression~\cite{AlsingWandelt2018}.

\begin{acknowledgments}

  The authors thank Christian Anderson for helpful discussion.

  Author contributions:
  MKT and TIY conceived the study.
  LH and TIY built an early prototype, whose initial calculations motivated the present method.
  MK developed the trace and importance-sampling methods; MKT developed the Galerkin projection method.
  MK and MKT performed the numerical experiments.
  All authors contributed to editing the final manuscript.

  MK is supported by the US Department of Energy (DOE) under Grant No. DE-AC02-76SF00515.
  TY is supported by the National Institutes of Health (NIH) under Grants No. P01CA272222 and 1R01CA285588.

\end{acknowledgments}

\appendix

\section{The large-noise limit}
\label{app:largenoise}

This appendix takes the Gaussian measurement model of Section~\ref{sec:problem}, $y = Z + \varepsilon$ with $\varepsilon \sim \mathcal{N}(0,\Sigma)$, and shows that the deterministic formula \eqref{eq:fimdet} is its large-noise limit.

When the measurement noise is large compared with the spread of the output, $\Sigma \gg \mathrm{Cov}(Z)$, conditioning on $y$ barely changes the law of $Z$.
At leading order it tilts the forward law by a factor linear in $\Sigma^{-1}(y - \EZ{Z})$, so that
$s^\eta_a(y) \approx \mathrm{Cov}(s_a, Z)\,\Sigma^{-1}(y - \EZ{Z})$.
Since $\mathrm{Cov}(s_a, Z) = \partial_a \EZ{Z}$, this gives
\begin{align}
  \label{eq:largenoise}
  \I^\eta = (\partial_\theta \EZ{Z})^\top\, \Sigma^{-1}\, (\partial_\theta \EZ{Z})
    + \bigO(\Sigma^{-2}) ,
\end{align}
which is \eqref{eq:fimdet} with the mean output in place of $f$.
Intrinsic fluctuations therefore enter only at second order in the measurement precision.
The linear-basis estimator of Section~\ref{sec:theory}, which for the data $y$ reads
$(\partial_\theta \EZ{Z})^\top \bigl(\mathrm{Cov}(Z) + \Sigma\bigr)^{-1}
(\partial_\theta \EZ{Z})$, agrees with \eqref{eq:largenoise} to this order.

\section{The full order of resolutions}
\label{app:recordinfo}

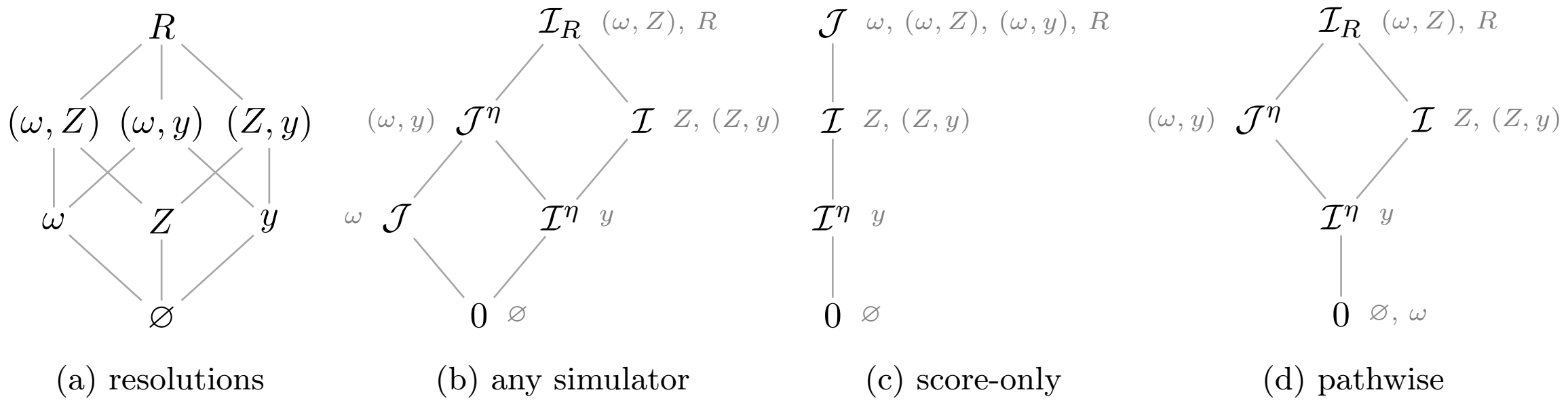
\begin{figure*}[t]
\centering
\tikzset{
  hv/.style={inner sep=1.5pt, font=\normalsize},
  le/.style={gray!70, line width=0.5pt},
  sl/.style={font=\scriptsize, text=gray},
}
\begin{tabular}{cccc}
\begin{tikzpicture}[x=1.05cm, y=0.95cm]
  \node[hv] (e)  at (0,0) {$\varnothing$};
  \node[hv] (w)  at (-1,1) {$\omega$};
  \node[hv] (z)  at (0,1)  {$Z$};
  \node[hv] (y)  at (1,1)  {$y$};
  \node[hv] (wz) at (-1,2) {$(\omega,Z)$};
  \node[hv] (wy) at (0,2)  {$(\omega,y)$};
  \node[hv] (zy) at (1,2)  {$(Z,y)$};
  \node[hv] (r)  at (0,3)  {$R$};
  \foreach \a/\b in {e/w,e/z,e/y,w/wz,w/wy,z/wz,z/zy,y/wy,y/zy,wz/r,wy/r,zy/r}
    \draw[le] (\a) -- (\b);
\end{tikzpicture}
&
\begin{tikzpicture}[x=1.0cm, y=0.95cm]
  \node[hv, label={[sl]right:$\varnothing$}] (0) at (0,0) {$0$};
  \node[hv, label={[sl]left:$\omega$}] (J) at (-0.8,1) {$\J$};
  \node[hv, label={[sl]right:$y$}] (Ie) at (0.8,1) {$\I^\eta$};
  \node[hv, label={[sl]left:$(\omega,y)$}] (Je) at (0,2) {$\J^\eta$};
  \node[hv, label={[sl]right:$Z,\,(Z,y)$}] (I) at (1.6,2) {$\I$};
  \node[hv, label={[sl]right:$(\omega,Z),\,R$}] (IR) at (0.8,3) {$\I_R$};
  \foreach \a/\b in {0/J,0/Ie,J/Je,Ie/Je,Ie/I,Je/IR,I/IR}
    \draw[le] (\a) -- (\b);
\end{tikzpicture}
&
\begin{tikzpicture}[x=1.0cm, y=0.95cm]
  \node[hv, label={[sl]right:$\varnothing$}] (0) at (0,0) {$0$};
  \node[hv, label={[sl]right:$y$}] (Ie) at (0,1) {$\I^\eta$};
  \node[hv, label={[sl]right:$Z,\,(Z,y)$}] (I) at (0,2) {$\I$};
  \node[hv, label={[sl]right:$\omega,\,(\omega,Z),\,(\omega,y),\,R$}] (J) at (0,3) {$\J$};
  \foreach \a/\b in {0/Ie,Ie/I,I/J}
    \draw[le] (\a) -- (\b);
\end{tikzpicture}
&
\begin{tikzpicture}[x=1.0cm, y=0.95cm]
  \node[hv, label={[sl]right:$\varnothing,\,\omega$}] (0) at (0,0) {$0$};
  \node[hv, label={[sl]right:$y$}] (Ie) at (0,1) {$\I^\eta$};
  \node[hv, label={[sl]left:$(\omega,y)$}] (Je) at (-0.8,2) {$\J^\eta$};
  \node[hv, label={[sl]right:$Z,\,(Z,y)$}] (I) at (0.8,2) {$\I$};
  \node[hv, label={[sl]right:$(\omega,Z),\,R$}] (IR) at (0,3) {$\I_R$};
  \foreach \a/\b in {0/Ie,Ie/Je,Ie/I,Je/IR,I/IR}
    \draw[le] (\a) -- (\b);
\end{tikzpicture}
\\[2pt]
(a) resolutions & (b) any simulator & (c) score-only & (d) pathwise
\end{tabular}
\caption{\label{fig:hasse}%
  (a)~Hasse diagram of the eight resolutions of a run, the subsets of
  $R = (\omega, Z, y)$, ordered by inclusion.
  (b)--(d)~Hasse diagrams of their informations. Resolutions with equal
  information share a vertex and are listed in gray beside it, and a line joins
  each information to the next larger one in the Loewner order.
  (b)~Any simulator. Because $y$ depends on the run only through $Z$, adding $y$
  to a resolution that contains $Z$ adds nothing, so $\I^\eta \preceq \I$; $\I_R$
  is infinite along every direction in which the output moves pathwise
  \eqref{eq:recordinfo}.
  (c)~Score-only simulator: the four resolutions containing $\omega$ carry the
  same information, and the order is the chain \eqref{eq:noisychain}.
  (d)~Pathwise simulator: the trace carries no information.
  The map from a resolution to its information is order-preserving, and (b)--(d)
  are the quotients of the cube (a) that it induces in each class of simulator.%
}
\end{figure*}

The eight resolutions of a run are the subsets of the record $R = (\omega, Z, y)$ and are ordered by inclusion like the corners of a cube (Fig.~\ref{fig:hasse}a).
Dropping a component never involves $\theta$, so by \eqref{eq:dpi} their informations preserve this order.
The empty resolution carries no information, the trace, the output, and the data carry $\J$, $\I$, and $\I^\eta$, and the pair $(\omega, y)$ carries the joint information $\J^\eta$ of \eqref{eq:jointinfo}.
The data depend on the run only through $Z$, by a kernel free of $\theta$, so adding $y$ to a resolution that already contains $Z$ adds nothing.
The pair $(Z, y)$ therefore carries $\I$, and $R$ carries the same information as $(\omega, Z)$.

The pair $(\omega, Z)$ behaves differently from the others, because its two components must be consistent with each other.
A specific output $z$ corresponds to a trace only if $z = F(\omega;\theta)$.
When $F$ depends on $\theta$, which pairs are consistent depends on $\theta$ as well, so a pair produced at one parameter can be impossible at a neighboring one.
A single run can rule out a neighbor with certainty; measuring both $\varepsilon$ and $Z = \theta + \varepsilon$, for instance, gives $\theta$ exactly.
Since the Fisher information counts how many samples it takes to distinguish neighboring parameters, and here the answer is one, the information is infinite.

Along a direction $v$ in which $F$ does not change, the consistent pairs stay put and only the law of $\omega$ tells neighboring parameters apart.
Therefore, with $Z_v = v^a Z_a$ the directional derivative along $v$, we have
\begin{align}
  \label{eq:recordinfo}
  v^\top \I_R\, v =
  \begin{cases}
    v^\top \J\, v , & Z_v \equiv 0 \text{ near } \theta, \\
    \infty , & \text{otherwise} ,
  \end{cases}
\end{align}
which we derive below.

In general, then, the eight resolutions carry five different nonzero informations, ordered as in Fig.~\ref{fig:hasse}b.
The trace information cannot be compared with $\I$ or $\I^\eta$, and the joint information cannot be compared with $\I$.

For a score-only simulator $Z_a \equiv 0$, so \eqref{eq:jointinfo} and \eqref{eq:recordinfo} both reduce to $\J$.
The four resolutions that contain $\omega$ carry the same information, and the order becomes the chain \eqref{eq:noisychain} (Fig.~\ref{fig:hasse}c).

For a pathwise simulator $\ell_a \equiv 0$, so the trace carries no information and $\J^\eta = \Ew{Z_a^\top G\, Z_b}$ (Fig.~\ref{fig:hasse}d).
If the measurement is noiseless, $y$ is a copy of $Z$, so that $\I^\eta = \I$ and $\J^\eta = \I_R$.
If the simulator is score-only and its output is sufficient for $\theta$, then $\I = \J$.

We now derive the consistency requirement for the law of $(\omega, Z)$.
There is no density in $z$; its mass is restricted to the graph $z = F(\omega;\theta)$.
Suppose a small step $\epsilon v$ in parameter space moves that graph on a set of traces of positive probability.
The laws before and after the step then put that probability in different places, so their total-variation and Hellinger distances stay finite as $\epsilon \to 0$ instead of shrinking in proportion to $\epsilon$.
A finite Fisher information would make the squared Hellinger distance vanish as $\epsilon^2$, so none describes them, and $v^\top \I_R v = \infty$.
If instead $Z_v \equiv 0$ in a neighborhood of $\theta$, the graph does not move along $v$, the conditional law of $Z$ given $\omega$ is the same point mass at both parameters, and by the chain rule for relative entropy only the law of $\omega$ contributes, giving $v^\top \I_R v = v^\top \J v$.
This is \eqref{eq:recordinfo}.

The same result is the noiseless limit of the joint information \eqref{eq:jointinfo}.
As the noise vanishes, $G$ diverges, and $v^\top \J^\eta v \to \infty$ unless $Z_v = 0$ almost surely, in which case it equals $v^\top \J v$.
The two descriptions differ only at parameters where $Z_v$ vanishes at $\theta$ itself but not nearby, where the limit of \eqref{eq:jointinfo} is finite while \eqref{eq:recordinfo} is infinite.

\section{Weak-derivative identities}
\label{app:weakderiv}

We collect the derivations of \eqref{eq:reinforce} and \eqref{eq:D2}.

Let $\phi$ be a test function on output space and recall the pushforward relation \eqref{eq:pushforward}, $\EZ{\phi} = \Ew{\phi \circ F}$.  Writing the right-hand side explicitly,
\begin{align}
  \mu_\phi(\theta) = \int \phi\bigl(F(\omega;\theta)\bigr)\,
                     P_\theta(\omega)\, d\omega ,
\end{align}
the parameter appears in two places: in the output map $F$ and in the trace measure $P_\theta$.
Differentiating and using
$\partial_a P_\theta = P_\theta\, \partial_a \log P_\theta$,
\begin{align}
  D_a = \partial_a \mu_\phi
    &= \int \nabla\phi \cdot \partial_a F \; P_\theta \, d\omega
     + \int \phi \; \partial_a P_\theta \, d\omega \nonumber \\
    &= \Ew{ \nabla\phi \cdot Z_a } + \Ew{ \phi\, \ell_a },
\end{align}
which is \eqref{eq:reinforce}.
Setting $\phi \equiv 1$ gives the normalization identity $\Ew{\ell_a} = 0$ used repeatedly in the main text; the analogous statement on the output side, $\EZ{s_a} = 0$, follows the same way.

At second order, define the second-order score, the noiseless counterpart of \eqref{eq:noisyS},
\begin{align}
  \label{eq:secondscore}
  S_{\mu\nu} = \frac{\partial_\mu\partial_\nu p_\theta}{p_\theta},
  \quad\text{so that}\quad
  \partial_\mu\partial_\nu \log p_\theta = S_{\mu\nu} - s_\mu s_\nu ,
\end{align}
for which the analogue of \eqref{eq:weakderivative} is
$D^{(2)}_{\mu\nu} = \partial_\mu\partial_\nu\mu_\phi = \EZ{\phi\,S_{\mu\nu}}$.
Differentiating the pushforward form once more, and using
$\partial_\mu\partial_\nu P_\theta = P_\theta\,\mathcal{L}_{\mu\nu}$ with
\begin{align}
  \label{eq:L2}
  \mathcal{L}_{\mu\nu}
    = \frac{\partial_\mu\partial_\nu P_\theta(\omega)}{P_\theta(\omega)}
    = \partial_\mu \ell_\nu + \ell_\mu \ell_\nu ,
\end{align}
produces five terms:
two from differentiating the output map twice, two cross terms in which one derivative hits the output map and one the measure, and one from differentiating the measure twice,
\begin{align}
  \label{eq:D2}
  D^{(2)}_{\mu\nu}
    &= \Ew{ Z_\nu^\top (\nabla^2\phi)\, Z_\mu + \nabla\phi \cdot Z_{\mu\nu} }
       \nonumber\\
    &\quad + \Ew{ (\nabla\phi\cdot Z_\mu)\,\ell_\nu
                + (\nabla\phi\cdot Z_\nu)\,\ell_\mu } \nonumber\\
    &\quad + \Ew{ \phi\,\mathcal{L}_{\mu\nu} },
\end{align}
where $Z_{\mu\nu} = \partial_\mu\partial_\nu Z$.
The trace Hessian $\partial_\mu \ell_\nu$ in \eqref{eq:L2} is accumulated by \eqref{eq:traceaccum} exactly as the score is.
The identity $\EZ{S_{\mu\nu}} = 0$, obtained by setting $\phi \equiv 1$, makes the centering in \eqref{eq:centered} harmless at second order as well as first.

\section{Lower bound and monotonicity}
\label{app:bound}

Let $L^2_0(p_\theta)$ be the space of centered square-integrable functions of $Z$ with inner product $\langle u,v\rangle = \EZ{uv}$, and let $V = \mathrm{span}\{\tphi_1,\dots,\tphi_K\} \subseteq L^2_0(p_\theta)$ with orthogonal projector $\Pi_V$.
Assume $M = \EZ{\tphi\tphi^\top}$ is invertible, i.e. the centered features are linearly independent in $L^2_0$.

\paragraph{The Galerkin solution is the orthogonal projection.}
The projection of $s_a$ onto $V$ is the unique $b_a^\top\tphi \in V$ whose residual is orthogonal to every basis element: $\langle s_a - b_a^\top \tphi, \tphi_k \rangle = 0$ for $k = 1,\dots,K$.
Written out, $M b_a = \EZ{s_a \tphi}$.  The right-hand side is $D_a$ by \eqref{eq:weakderivative} together with $\EZ{s_a} = 0$, so $b_a = M^{-1}D_a = B_a$, which is \eqref{eq:projection}.
Hence $\Pi_V s_a = B_a^\top \tphi$.

\paragraph{Proof of \eqref{eq:lowerbound}.}
Fix $v \in \R^N$ and set $s_v = \sum_a v_a s_a \in L^2_0$.  Since $\Pi_V$ is linear, $\Pi_V s_v = \sum_a v_a B_a^\top\tphi = (Bv)^\top\tphi$, and therefore
\begin{align}
  \norm{\Pi_V s_v}^2 = (Bv)^\top M (Bv)
    = v^\top D^\top M^{-1} D\, v = v^\top \Ihat v,
\end{align}
using $B = M^{-1}D$ and the symmetry of $M$.
Meanwhile $\norm{s_v}^2 = \EZ{s_v^2} = v^\top \I v$ by \eqref{eq:fimdef}.
Because an orthogonal projection is a contraction, $\norm{\Pi_V s_v} \le \norm{s_v}$, so $v^\top \Ihat v \le v^\top \I v$ for every $v$, i.e. $\Ihat \preceq \I$.
Pythagoras gives the deficiency \eqref{eq:deficiency} in the form $v^\top(\I - \Ihat)v = \norm{s_v - \Pi_V s_v}^2$.~$\blacksquare$

\paragraph{Rank, without assuming $M$ invertible.}
The proofs above assume $M$ is invertible.
The boundary test of Section~\ref{sec:boundaryconfirm} relies only on $\Ihat$ and $D$ having the same null space, and that holds without the assumption.
Let $\Ihat_K = D^\top M^{+} D$ with $M^{+}$ the pseudoinverse.
For any $c \in \mathrm{null}(M)$ we have $\EZ{(c^\top\tphi)^2} = c^\top M c = 0$, so $c^\top\tphi = 0$ almost surely and hence $c^\top D_a = \EZ{(c^\top\tphi)\, s_a} = 0$: every column of $D$ lies in $\mathrm{range}(M)$.
Since $M^{+}$ is positive semidefinite, $u^\top \Ihat_K u = \norm{(M^{+})^{1/2} D u}^2$ vanishes if and only if $Du \in \mathrm{null}(M^{+}) = \mathrm{null}(M)$, which together with $Du \in \mathrm{range}(M)$ forces $Du = 0$.
Therefore
\begin{align}
  \label{eq:rankidentity}
  \mathrm{null}(\Ihat_K) = \mathrm{null}(D),
  \qquad
  \mathrm{rank}(\Ihat_K) = \mathrm{rank}(D),
\end{align}
identically, for every basis and every $M$.  A degenerate overlap matrix only records redundant features and cannot produce a rank drop.  Combining \eqref{eq:rankidentity} with \eqref{eq:lowerbound}, $\I u = 0$ implies $u^\top \Ihat_K u \le u^\top \I u = 0$ and hence $Du = 0$: every boundary of the model manifold is a boundary of the $K$-moment manifold.
The converse does not follow, and the rank test of Section~\ref{sec:boundaryconfirm} makes use of the asymmetry.

\paragraph{Monotonicity.}
If $V \subseteq V'$ then $\Pi_V = \Pi_V \Pi_{V'}$, so $\norm{\Pi_V s_v} \le \norm{\Pi_{V'} s_v}$ and hence $\Ihat_V \preceq \Ihat_{V'} \preceq \I$.
Equality $\Ihat_V = \I$ holds if and only if $s_a \in V$ for every $a$ (up to $p_\theta$-null sets), and $\Ihat_V \to \I$ whenever $\bigcup V$ is dense in $L^2_0(p_\theta)$.

\paragraph{Finite-sample caveat.}
For convenience, we collect properties about population quantities.
The estimate $\Ihat = \Dhat^\top \Mhat^{-1} \Dhat$ formed from $n$ samples is a nonlinear function of two noisy matrices and is \emph{not} guaranteed to satisfy \eqref{eq:lowerbound}; nor is the pseudoinverse-truncated version used in practice, which perturbs $\Mhat$ deliberately.
The bound describes the systematic component of the error, which is why it shows up cleanly in the truncation plateaus and basis sequences of Figures~\ref{SM-fig:fimconvergence} and~\ref{SM-fig:fimbasis} of the Supplemental Material.
It is not a guarantee about any individual estimate, least of all where $\Mhat$ is ill-conditioned, as for the small radial bases of Figure~\ref{SM-fig:fimbasis}, where $\Mhat^{-1}$ amplifies sampling noise without bound.
Appendix~\ref{app:bias} computes the leading finite-sample departure from \eqref{eq:lowerbound} explicitly.

\section{Finite-sample bias of the estimator}
\label{app:bias}

This appendix makes the finite-sample caveat of Appendix~\ref{app:bound} quantitative.
To leading order in $1/n$ the bias of $\Ihat$ is a positive semidefinite square, so the estimator overstates the information the basis resolves, and averaging over replicates does not remove the excess.
Because $\Mhat$ and $\Dhat$ are built from the same draws, the squared quantity is the residual of the per-sample integrand about the fitted score, and its size is set by how much of the trace score the basis can explain.
Numerical checks of the statements below are collected in \SMref{sm:bias}.

\paragraph{Expansion.}
Write the two estimated matrices as their population values plus fluctuations,
\begin{align}
  \label{eq:biasfluct}
  \Mhat = M + \mathcal{E}, \qquad \Dhat = D + \delta ,
\end{align}
with $\E{\delta} = 0$.
Writing the per-sample contribution to $\Dhat$ from \eqref{eq:reinforce} as $\chi^{(i)}_{ka} = \nabla\phi_k \!\cdot\! (Z_a)_i + \phi_k\,\ell_a^{(i)}$, both fluctuations are sample means of $n$ i.i.d.\ terms,
\begin{align}
  \label{eq:biassamplemeans}
  \delta = \frac1n \sum_i \big( \chi^{(i)} - D \big),
  \quad
  \mathcal{E} = \frac1n \sum_i \big( \tphi_i\tphi_i^\top - M \big),
\end{align}
and are therefore $\bigO(n^{-1/2})$.
Because $\Mhat$ is centered on the \emph{sample} mean of $\phi$, $\E{\mathcal{E}} = -M/n$ is not zero; this is the familiar $n$ versus $n-1$ normalization of a sample covariance.
Expanding $\Mhat^{-1} = M^{-1} - M^{-1}\mathcal{E}M^{-1} + M^{-1}\mathcal{E}M^{-1}\mathcal{E}M^{-1} - \cdots$ and collecting $\Ihat = \Dhat^\top\Mhat^{-1}\Dhat$ by order, the term linear in $\delta$ has zero mean, the term linear in $\mathcal{E}$ contributes $-D^\top M^{-1}\E{\mathcal{E}}M^{-1}D = \Ihat_K/n$, and
\begin{align}
  \label{eq:biasterms}
  \E{\Ihat} - \Ihat_K
  = \frac{\Ihat_K}{n} + \E{T_1} + \E{T_2} + \E{T_3} + \bigO(n^{-2}),
\end{align}
where, with $B = M^{-1}D$ as in \eqref{eq:projection},
\begin{align}
  \label{eq:biasT}
  T_1 &= \delta^\top M^{-1}\delta , \notag \\
  T_2 &= -\big( \delta^\top M^{-1}\mathcal{E}B
               + B^\top\mathcal{E}M^{-1}\delta \big) , \\
  T_3 &= B^\top \mathcal{E}\,M^{-1}\mathcal{E}\,B . \notag
\end{align}
The third-order terms have expectations of order $n^{-2}$, because the third cumulant of a sample mean is.
The cross term $T_2$ would vanish in expectation if $\delta$ and $\mathcal{E}$ were uncorrelated, but they are averages over the same $n$ draws, so
\begin{align}
  \label{eq:crosscov}
  \mathrm{Cov}\big(\delta_{ka},\,\mathcal{E}_{jl}\big)
  = \frac1n\,\mathrm{Cov}\big(\chi^{(i)}_{ka},\,
      \tphi_{j}^{(i)}\tphi_{l}^{(i)}\big)
\end{align}
is generically nonzero, and $\E{T_2}$ is of the same order as $\E{T_1}$ and $\E{T_3}$.

\paragraph{The bias is a square.}
Write the fitted score as $\Pi_V s_a = B_a^\top\tphi$, the Galerkin projection of $s_a$ onto the basis (Section~\ref{sec:properties}), and $\tau = \tphi^\top M^{-1}\tphi$ for the leverage, which satisfies $\EZ{\tau} = K$ exactly.
Taking expectations term by term in \eqref{eq:biasT} gives
$\E{T_1} = \frac1n\big(\Ew{\chi_a^\top M^{-1} \chi_b} - (\Ihat_K)_{ab}\big)$,
$\E{T_2} = -\frac1n\big(\Ew{(\Pi_V s_b)\, \chi_a^\top M^{-1}\tphi}
+ \Ew{(\Pi_V s_a)\, \chi_b^\top M^{-1}\tphi} - 2(\Ihat_K)_{ab}\big)$ and
$\E{T_3} = \frac1n\big(\EZ{(\Pi_V s_a)(\Pi_V s_b)\,\tau} - (\Ihat_K)_{ab}\big)$.
The $\Ihat_K$ terms cancel, and what remains is a square:
\begin{align}
  \label{eq:biassquare}
  \E{\Ihat} - \Ihat_K
    = \frac1n\, \Ew{ \rho_a^\top M^{-1} \rho_b }
      + \frac{\Ihat_K}{n} + \bigO(n^{-2}),
\end{align}
\begin{align}
  \label{eq:biasresidual}
  \rho_a \;=\; \chi_a - (\Pi_V s_a)\,\tphi \;\in\; \R^K .
\end{align}
The bias is therefore positive semidefinite, and the estimator is biased upward.
The squared quantity is the residual of the per-sample integrand about its rank-one fitted form $(\Pi_V s_a)\,\tphi$, which is small when the fitted score describes the integrand well.
Every factor in \eqref{eq:biassquare} is already formed by the estimator, so the bias can be estimated on the same draws at the cost of one further $\bigO(nKN)$ pass and no additional simulation.
We write $\mathcal{B}$ for the right-hand side of \eqref{eq:biassquare} and $\widehat{\mathcal{B}}$ for its sample version, in which $M$, $D$ and $\Pi_V s$ are replaced by their estimates.

\paragraph{Marginalization and truncation.}
For a score-only simulator $\chi_a = \tphi\,\ell_a$, and \eqref{eq:biassquare} becomes $\frac1n\Ew{\tau\,r_a r_b} + \Ihat_K/n$ with $r = \ell - \Pi_V s$, the residual of the \emph{trace} score against its fit.
Because $s_a = \Ew{\ell_a \mid Z}$ while $\tau$ and $\Pi_V s$ are functions of $Z$ alone, that residual splits as
\begin{align}
  \label{eq:biassplit}
  \Ew{\tau\, r_a r_b}
    &= \underbrace{\Ew{\tau\,\mathrm{Cov}(\ell_a,\ell_b \mid Z)}}
        _{\text{marginalization}} \nonumber \\
    &\quad + \underbrace{\Ew{\tau\,(s-\Pi_V s)_a (s-\Pi_V s)_b}}
        _{\text{truncation}} .
\end{align}
The first term is what no basis reaches; the second vanishes as the basis improves.
If the leverage is treated as uncorrelated with what it multiplies, $\Ew{\tau X} \approx K\,\Ew{X}$, the marginalization term is approximately $(K/n)(\J - \I)$, since $\Ew{\mathrm{Cov}(\ell \mid Z)} = \J - \I$.
Two consequences follow.
First, $\J$ is a plain Monte Carlo average over trace scores that needs no basis, so the ratio $\mathrm{tr}(\J)/\mathrm{tr}(\I)$ is available before any of this machinery is built and predicts whether the bias will be a problem.
Second, no choice of basis reduces the first term of \eqref{eq:biassplit}.
Reducing it means reducing the missing information itself, by observing the trajectory more densely or by conditioning the trace score on the observation, which would be a different method.

\paragraph{Comparison with disjoint samples.}
Had $\Mhat$ and $\Dhat$ been estimated from disjoint sets of draws, $\delta$ and $\mathcal{E}$ would be independent, $\E{T_2}$ would vanish, and the bias would be $\Ihat_K/n + \E{T_1} + \E{T_3}$.
Diagonalizing $M = U\Lambda U^\top$ and writing $C_k = \mathrm{Cov}\big(U_k^\top \chi^{(i)}\big) \in \R^{N\times N}$ for the covariance of the per-sample integrand in mode $k$,
\begin{align}
  \label{eq:biasmodes}
  \E{T_1} = \frac1n \sum_{k=1}^{K} \frac{C_k}{\lambda_k} ,
\end{align}
a sum of $K$ positive semidefinite contributions, one per mode, each inflated by $1/\lambda_k$.
A mode with $d_k = U_k^\top D = 0$ still contributes $C_k/(n\lambda_k)$, so adding modes adds bias whether or not they carry information.
Equation~\eqref{eq:biasmodes} is the square \eqref{eq:biassquare} with the residual taken about the mean $D_a$ instead of the fitted form.
The term $\E{T_3}$, which involves the fluctuations of $\Mhat$ alone, does not vanish with disjoint draws.

For a score-only simulator the same approximation $\Ew{\tau X} \approx K\,\Ew{X}$ makes the comparison explicit.
With $n$ draws for each matrix, the bias is approximately
\begin{align}
  \label{eq:biascompare}
  \tfrac1n\bigl[K(\J - \Ihat_K) + \Ihat_K\bigr]
  \quad\text{and}\quad
  \tfrac1n\bigl[K\J + (K-1)\,\Ihat_K\bigr]
\end{align}
with shared and disjoint draws, respectively; splitting a fixed budget into halves doubles the second.
Sharing the draws therefore removes about $2(K-1)\Ihat_K/n$, the cross term, which is a large fraction of the bias when $\J \approx \Ihat_K$ and a small one when $\J \gg \Ihat_K$.
For simulators with a pathwise term no such general statement holds.

This bears on sample splitting.
Cross-fitting, learning a basis on one half of the samples, and subtracting an estimate of \eqref{eq:biasmodes} each give up or ignore the cross term, and where $\J \approx \I$ we observed all three perform worse than the plain estimator (\SMref{sm:bias}).
Where $\J \gg \I$ the cross term is a small part of the bias, and splitting must be judged on its own merits.
Unfortunately, $\J \approx \I$ is also the regime in which an output likelihood is nearly available, so the cancellation is strongest where the estimator is least needed.

The same comparison locates the weakness of the noise-floor criterion for basis size, Eq.~\eqref{SM-eq:noisefloor} of the Supplemental Material.
That criterion assigns each mode the flat contribution $\Ihat/n$, which amounts to $C_k \approx \lambda_k \Ihat$ in \eqref{eq:biasmodes} and sums to $(K/n)\,\Ihat$.
For a score-only simulator the approximation above gives instead $C_k \approx \lambda_k \J - d_k d_k^\top$, which sums to $(K\J - \Ihat_K)/n$.
The criterion thus puts the output score where the trace score belongs, and it underestimates the bias by roughly the factor $\J/\I$, which is large where the marginalization discards much.

\paragraph{Using the bias estimate.}
Equation~\eqref{eq:biassquare} is a population statement, and its sample version does not track the realized error of a single run.
It is useful instead as an error budget along a chosen direction $v$, through the ratio $v^\top \widehat{\mathcal{B}} v / v^\top \Ihat v$.
For the binding reaction the bias concentrates in the sloppy direction, the direction the geodesic follows, and summarizing it by the matrix trace understates it by about an order of magnitude (\SMref{sm:bias}).

The ratio means different things at a generic point and at a boundary.
At a generic point $\lambda_{\min}$ is a number one wants to quote, and the ratio is its relative error.
At a boundary $\lambda_{\min}\to 0$, so the ratio diverges however well the estimator is behaving.
What matters there is the \emph{absolute} scale $v^\top\widehat{\mathcal{B}}v$, the smallest eigenvalue the run can resolve.
Since $\mathcal{B} = \bigO(n^{-1})$, that floor falls as $n^{-1}$, and a boundary is identified by $\lambda_{\min}$ falling below a floor that itself falls as $n^{-1}$.
The floor scales as $K\,v^\top(\J-\I)v/n$, so the number of samples needed to resolve a boundary is set by the missing information there and is finite, and the estimator is a sieve, consistent as $K\to\infty$ and $n\to\infty$ with $K/n\to 0$.

\paragraph{Why the bias cannot simply be subtracted.}
Subtracting $\widehat{\mathcal{B}}$ fails for a structural reason, unrelated to the range of the expansion.
Suppose $T$ were unbiased for $\Ihat_K$ and positive semidefinite with probability one, and let $v$ satisfy $v^\top \Ihat_K v = 0$.
Then $\E{v^\top T v} = 0$ while $v^\top T v \ge 0$ almost surely, so $v^\top T v = 0$ almost surely: the sample would have to identify $\mathrm{null}(\Ihat_K)$ exactly, at every $n$.
The two properties are incompatible wherever $\Ihat_K$ is singular, which happens exactly at the manifold boundaries the method is meant to locate.
Away from a boundary they are compatible but tightly constrained, since $\mathrm{P}(v^\top T v > t\,v^\top \Ihat_K v) \le 1/t$ for a nonnegative unbiased $v^\top T v$.
Positivity cannot be given up: a metric estimate that is not positive semidefinite has no square root, so metric arc length and the softest eigendirection both cease to be defined.
In our tests $\Ihat - \widehat{\mathcal{B}}$ often left the positive semidefinite cone and was less accurate than the uncorrected estimate (\SMref{sm:bias}).

A correction compatible with positivity must leave some positive bias.
Writing $\Ihat = \sum_q \hat d_q \hat d_q^\top$ in the whitened eigenbasis of $\Mhat$, the bias decomposes over the same modes,
$\widehat{\mathcal{B}} = \sum_q \widehat{\mathcal{B}}^{(q)}$, and scaling each rank-one term instead of subtracting from it,
\begin{align}
  \label{eq:shrink}
  \Ihat_{\text{shrunk}} = \sum_q c_q\, \hat d_q \hat d_q^\top ,
  \quad
  c_q = \max\Bigl(0,\, 1 -
     \tfrac{ \mathrm{tr}\,\widehat{\mathcal{B}}^{(q)} }{ \lVert \hat d_q\rVert^2 }
   \Bigr),
\end{align}
gives a nonnegative combination of positive semidefinite terms and is therefore positive semidefinite by construction.
Its trace is the positive part of $\mathrm{tr}\,\Ihat - \mathrm{tr}\,\widehat{\mathcal{B}}$, so no free constant enters, and where the estimated bias is small the shrinkage does almost nothing.
It does not replace basis selection: on an over-complete basis, discarding modes outright also removes the variance those modes contribute, and in our tests it remained the better choice (\SMref{sm:bias}).

\section{\texorpdfstring{$\alpha$}{alpha}-connections}
\label{app:connections}

We derive \eqref{eq:connection}.
Amari's $\alpha$-connection of the first kind is \eqref{eq:alphaconn}.
Substituting $\partial_\mu\partial_\nu \log p_\theta = S_{\mu\nu} - s_\mu s_\nu$ from \eqref{eq:secondscore},
\begin{align}
  \Gamma^{(\alpha)}_{\mu\nu,\beta}
    &= \EZ{ \Bigl( S_{\mu\nu} - s_\mu s_\nu
            + \tfrac{1-\alpha}{2} s_\mu s_\nu \Bigr) s_\beta } \nonumber\\
    &= \EZ{ S_{\mu\nu} s_\beta }
       - \tfrac{1+\alpha}{2}\, \EZ{ s_\mu s_\nu s_\beta },
  \label{eq:alphaconn2}
\end{align}
since $1 - \tfrac{1-\alpha}{2} = \tfrac{1+\alpha}{2}$.
This form reconciles the two coefficient conventions that appear in the literature: the $\tfrac{1-\alpha}{2}$ of \eqref{eq:alphaconn} multiplies the score outer product accompanying
$\partial_\mu\partial_\nu\log p_\theta$, while the $-\tfrac{1+\alpha}{2}$ of \eqref{eq:alphaconn2} multiplies the third
cumulant once the second-order score has been introduced.

Both terms are now expectations of products of quantities we can project.
For the first, expand $S_{\mu\nu}$ in the centered basis as $S_{\mu\nu} \approx C_{\mu\nu}^\top \tphi$.
The normal equations are $M C_{\mu\nu} = \EZ{S_{\mu\nu}\tphi} = D^{(2)}_{\mu\nu}$, the second equality holding because $\EZ{S_{\mu\nu}} = 0$ makes centering immaterial (Appendix~\ref{app:weakderiv}).
Hence $C_{\mu\nu} = M^{-1}D^{(2)}_{\mu\nu}$ and
\begin{align}
  \EZ{ S_{\mu\nu} s_\beta }
    &\approx C_{\mu\nu}^\top\, \EZ{\tphi\tphi^\top}\, B_\beta
     = C_{\mu\nu}^\top M B_\beta \nonumber\\
    &= \bigl(D^{(2)}_{\mu\nu}\bigr)^\top M^{-1} D_\beta .
\end{align}
For the second, substituting $s_\mu \approx B_\mu^\top\tphi$ three times gives
\begin{align}
  \EZ{ s_\mu s_\nu s_\beta }
    &\approx \sum_{ijk} B_{\mu i} B_{\nu j} B_{\beta k}\,
            \EZ{\tphi_i \tphi_j \tphi_k} \nonumber \\
    &= T(B_\mu, B_\nu, B_\beta),
\end{align}
with $T$ as in \eqref{eq:amaritensor}.  Combining the two yields
\eqref{eq:connection}.

Two remarks. First, the centering of $T$ is essential:
$\EZ{s_\mu s_\nu s_\beta}$ is a third \emph{cumulant} of the score,
and only the centered features reproduce it; an uncentered
$\EZ{\phi\otimes\phi\otimes\phi}$ would contribute spurious terms proportional
to $\mu_\phi$. Second, \eqref{eq:connection} involves $M^{-1}$ three times
through $B$, so its conditioning is cubically worse than that of
\eqref{eq:galerkinfim}. This is why connections tolerate an ill-conditioned overlap matrix less well
than the metric does: in Figure~\ref{SM-fig:fimbasis} the connection error exceeds
the metric error at every basis size, and both degrade as a radial basis is
over-expanded.

The Christoffel symbols of the second kind follow by raising an index with the
estimated metric,
$\Gamma^{\mu}_{\nu\beta} = \Ihat^{\mu\lambda}\Gamma_{\nu\beta,\lambda}$,
as in \eqref{eq:geodesic} with $\Ihat$ in place of $\I$; integration needs only their contraction along the velocity (Section~\ref{sec:connections}).

\section{Gillespie trace quantities}
\label{app:gillespie}

For a reaction network with propensities $a_r(x;\theta)$ depending on the state
$x$, a Gillespie trace over $[0,T]$ consists of waiting times $\tau_m$ and
reaction indices $j_m$.  Its log-probability is
\begin{align}
  \label{eq:gillespielogp}
  \log P_\theta(\omega)
    = \sum_m \Bigl[ \log a_{j_m}(x_m;\theta) - \tau_m\, a_0(x_m;\theta) \Bigr],
\end{align}
with $a_0 = \sum_r a_r$ the total propensity in state $x_m$, which is
\eqref{eq:tracelogp} for this simulator.  Differentiating termwise gives the
score and its Hessian, accumulated as the simulation proceeds:
\begin{align}
  \ell_a       &\mathrel{+}= \partial_a \log a_{j_m} - \tau_m\,\partial_a a_0, \\
  \partial_b \ell_a &\mathrel{+}= \partial_b\partial_a \log a_{j_m}
                       - \tau_m\, \partial_b\partial_a a_0 .
\end{align}
For mass-action propensities these derivatives are elementary; in logarithmic
parameters $\theta = \log k$ they are simpler still, since each propensity is
linear in its own rate constant.

\paragraph{Trace information in logarithmic rates.}
Write $a_r = k_r h_r(x)$ and $\theta_r = \log k_r$.  Only the terms belonging to
reaction $r$ survive differentiation, and the per-step increments above sum to a
difference of two quantities the run already accumulates,
\begin{align}
  \label{eq:gillespietracescore}
  \ell_r = \sum_m \delta_{j_m r} - \Phi_r ,
  \qquad
  \Phi_r = \int_0^T \! a_r\bigl(x(t);\theta\bigr)\, dt ,
\end{align}
the number of firings of reaction $r$ minus its integrated propensity.
Differentiating once more gives $\partial_s \ell_r = -\delta_{rs}\Phi_r$, with no cross terms, so the trace information \eqref{eq:traceinfo} is diagonal:
\begin{align}
  \label{eq:tracediag}
  \J_{rs} = \delta_{rs}\, \Ew{\Phi_r} .
\end{align}
The trace measure is a genuine likelihood in $\theta$, so the information
identity applies and \eqref{eq:tracediag} may equally be read off the outer
product $\Ew{\ell_r \ell_s}$ of \eqref{eq:traceinfo}. Since
\eqref{eq:gillespietracescore} has zero mean (it is the terminal value of a
martingale, the compensated counting process of reaction $r$), the diagonal
entry $\Ew{\Phi_r}$ is the expected number of firings of that reaction.

Two features of \eqref{eq:tracediag} are used in
Sections~\ref{sec:tracebound} and \ref{sec:cost}. The trace metric never couples rate constants,
whatever the network. And each entry is an event count, so it grows with the rate scale when the
rates of a reversible pair are raised together, as along the fast-equilibrium ray of
Section~\ref{sec:boundarystructure}, where $v^\top\J v$ grows as $e^{c}$.
(Raising a single rate in isolation need not increase its own count without
bound, since the reactions that supply its reactants can throttle it.) Both statements are exact, and neither survives marginalization:
$\I$ is generically dense, and in the fast limit it collapses rather than grows.

\paragraph{Cumulative scores.}
When observables are recorded at several times $\{t_\mu\}$, variance can be
reduced by pairing each observable with the \emph{partial} score accumulated up
to its own observation time,
\begin{align}
  \ell^{(\le t_\mu)}_a = \sum_{m:\, t_m \le t_\mu}
    \partial_a \log q_m(\cdot \mid \theta),
\end{align}
rather than the total trace score. This is unbiased, because the increments after
$t_\mu$ have zero conditional mean and are uncorrelated with an observable
already determined, and it removes the contribution of late-time randomness
to the variance of early-time observables. In practice the partial sums are
stored during the run and the appropriate prefix retrieved by binary search.

\section{The transport route: Stein and pathwise estimators}
\label{app:alternatives}

The method of the main text reaches the output score through the trace measure. A second route, available under different hypotheses, reaches it through the \emph{transport} of probability mass in output space. It needs no access to the simulator's internal random choices, and in its strong form it gives the score \emph{pointwise}, not only its projection onto a basis. Neither its requirements nor those of Section~\ref{sec:theory} imply the other, so we give the construction in full.

\subsection{Setup and the transport identity}
\label{app:transport}

Assume the simulator admits a smooth reparameterization,
\begin{align}
  \label{eq:reparam}
  Z = G(\xi;\theta), \qquad \xi \sim Q \text{ fixed, independent of } \theta,
\end{align}
so that all $\theta$-dependence is carried by a differentiable map and the base
randomness is inert.  This is the setting of the reparameterization
gradient~\cite{Kingma2014,Mohamed2020}.  Two objects are then available from
each run without any knowledge of $P_\theta(\omega)$: the output $z$ itself,
and the pathwise sensitivity $\partial_\mu Z$ obtained by AD through $G$ at
fixed $\xi$.

Define the \emph{velocity field} on output space,
\begin{align}
  \label{eq:velocity}
  v_\mu(z) = \Ew{ \partial_\mu Z \mid Z = z } \in \R^d,
\end{align}
the average rate at which samples sitting at $z$ are displaced when
$\theta_\mu$ is varied, and write
\begin{align}
  \label{eq:steinscore}
  g(z) = \nabla_z \log p_\theta(z)
\end{align}
for the gradient of the log-density with respect to the \emph{output}, which we
call the Stein score to distinguish it from the parameter score $s_\mu$.

The two are linked by conservation of probability.  For any test function
$\varphi$, differentiating $\EZ{\varphi}$ in the two available representations
gives
\begin{align}
  \label{eq:weakstein}
  \EZ{ \varphi\, s_\mu } = \partial_\mu \EZ{\varphi}
    = \EZ{ \nabla\varphi \cdot v_\mu },
\end{align}
the left equality by \eqref{eq:weakderivative} and the right by
differentiating under the integral in \eqref{eq:reparam}.  Integrating the
right-hand side by parts,
\begin{align}
  \EZ{ \nabla\varphi \cdot v_\mu }
    &= \int p_\theta\, v_\mu \cdot \nabla\varphi \; dz
     = - \int \varphi\, \nabla \cdot \bigl( p_\theta v_\mu \bigr)\, dz
       \nonumber \\
    &= - \EZ{ \varphi \bigl( \nabla\cdot v_\mu + v_\mu \cdot g \bigr) },
\end{align}
where the boundary term is discarded.  Since $\varphi$ was arbitrary, the
integrands agree almost everywhere:
\begin{align}
  \label{eq:transport}
  \boxed{\; s_\mu(z) = -\,\nabla \cdot v_\mu(z) \;-\; v_\mu(z) \cdot g(z) \;}
\end{align}

Equation \eqref{eq:transport} is the continuity equation for the family
$p_\theta$ written in logarithmic form: it says the parameter score is the
negative divergence of the flow that carries the distribution, corrected for
the flow's motion relative to the density gradient.  It converts the problem of
finding $s_\mu$, a $\theta$-derivative of an unknown density, into two problems
posed entirely in output space: estimating a velocity field and estimating a
density gradient.

\subsection{Weak form: recovering the Galerkin estimator}
\label{app:weakform}

Equation \eqref{eq:weakstein} already suffices for the metric. Taking $\varphi$ to run over a basis
$\{\phi_k\}$ gives
\begin{align}
  \label{eq:steinD}
  D_{k\mu} = \EZ{ \nabla\phi_k \cdot v_\mu },
\end{align}
which is estimated by the sample mean of $\nabla\phi_k(z_i)\cdot\partial_\mu Z_i$
over runs.  Assembling $M = \EZ{\tphi\tphi^\top}$ as before and forming
$\Ihat = D^\top M^{-1} D$ returns the estimator of the main text.

Equation~\eqref{eq:steinD} is the pathwise term of \eqref{eq:reinforce}, so this construction is the main method specialized to a fully reparameterizable simulator, for which the likelihood-ratio term vanishes. The trace score is then unnecessary, because the transport identity supplies $D$ from output-space quantities alone, and the method applies to a black box that can be differentiated but not inspected.  All the properties
of Section~\ref{sec:properties}, the lower bound included, carry over unchanged.

\subsection{Strong form: pointwise score recovery}
\label{app:strongform}

Solving \eqref{eq:transport} pointwise gives $s_\mu(z)$ itself as a function, and the FIM then follows from the sample covariance
$\Ihat = \widehat{\mathrm{Cov}}(s)$ with no projection and hence no truncation
deficit.  Two regressions are required.

\paragraph{Stage one: the Stein score.}
Setting $v_\mu \to$ a constant direction in \eqref{eq:weakstein}, or
equivalently integrating by parts directly, gives Stein's identity
\begin{align}
  \label{eq:steinid}
  \EZ{ \nabla_m \phi } = -\,\EZ{ \phi\, g_m }
  \qquad \text{for all } \phi,
\end{align}
which characterizes $g$ without reference to $\theta$ at all.  Expanding
$g_m \approx \sum_k \alpha_{mk}\tphi_k$ and testing against each $\tphi_l$ turns
\eqref{eq:steinid} into the linear system
\begin{align}
  \label{eq:steinsolve}
  M \alpha_m = -\,\EZ{ \nabla_m \phi },
\end{align}
with the same overlap matrix $M$.  This is the score-matching estimator of the
density gradient~\cite{Hyvarinen2005,Li2018,Song2019} restricted to a finite
basis.  Stein's identity with constant $\phi$ gives $\EZ{g} = 0$, so the
right-hand side of \eqref{eq:steinsolve} equals $\EZ{\tphi\, g_m}$ and lies in
the range of $M$ by the argument of Appendix~\ref{app:bound}.  The
pseudoinverse solution $\alpha_m = -M^{+}\EZ{\nabla_m\phi}$ therefore returns
$\Pi_V g_m$, and an ill-conditioned or singular $M$ only records redundant
features, as in the Galerkin estimator.  Kernel Stein
estimators~\cite{Li2018} place one kernel at each sample, so their Gram matrix
grows with $n$ and must be regularized; with a fixed basis much smaller than
$n$, the remaining difficulty is sampling noise in $\Mhat$, which is handled by
the same truncation as in Appendix~\ref{app:bias}.

\paragraph{Stage two: the velocity field.}
The field $v_\mu$ is a conditional expectation, \eqref{eq:velocity}, and is
obtained by least-squares regression of the observed pathwise sensitivities
onto the same basis.  Writing $v_{\mu m} \approx \sum_k \beta_{\mu m k}\phi_k$,
the coefficients solve
\begin{align}
  \label{eq:velsolve}
  \Psi \beta_{\mu m} \simeq \bigl( \partial_\mu Z_m \bigr)_{i=1}^n ,
\end{align}
with $\Psi_{ik} = \phi_k(z_i)$ the design matrix, solved with the pseudoinverse of $\Psi$ for the same reason.  Unlike
stage one this is an ordinary regression: the target is directly observed.

\paragraph{Assembly.}
With $\alpha$ and $\beta$ in hand, both terms of \eqref{eq:transport} are
explicit functions of $z$, since the basis is differentiable:
\begin{align}
  \label{eq:steinassemble}
  s_\mu(z) &\approx
    - \sum_{m,k} \beta_{\mu m k}\, \nabla_m \phi_k(z) \nonumber \\
    &\quad - \sum_{m,k,l} \beta_{\mu m k}\, \alpha_{m l}\,
              \phi_k(z)\,\phi_l(z).
\end{align}
Evaluating \eqref{eq:steinassemble} at the samples and forming the sample
covariance gives $\Ihat$.  Because the identity $\EZ{s_\mu} = 0$ is not imposed
by construction, the sample mean of \eqref{eq:steinassemble} is a free
diagnostic: departures from zero measure the combined error of the two
regressions, and we recommend monitoring it.

\subsection{Second derivatives}
\label{app:steinsecond}

Both forms extend to the second-order quantities required for the connections
of Section~\ref{sec:connections}, and the two extensions differ in cost.

\paragraph{Weak form.}
Differentiating \eqref{eq:weakstein} once more under the integral gives
\begin{align}
  \label{eq:steinD2}
  D^{(2)}_{\mu\nu,k}
    = \partial_\mu\partial_\nu \EZ{\phi_k}
    = \Ew{ Z_\nu^\top (\nabla^2\phi_k)\, Z_\mu + \nabla\phi_k \cdot Z_{\mu\nu} },
\end{align}
which is exactly the first line of \eqref{eq:D2}, the remaining lines being the
trace-score contributions that vanish under \eqref{eq:reparam}.  The only new
ingredient is the second pathwise derivative $Z_{\mu\nu}$, available by a
second application of AD, and \eqref{eq:steinD2} substitutes directly into the
Galerkin connection \eqref{eq:connection}.  This is the cheap route, and it is
the one we would use in practice.

\paragraph{Strong form.}
Recovering $\partial_\nu s_\mu$ pointwise requires differentiating
\eqref{eq:transport} with respect to $\theta_\nu$ at fixed $z$:
\begin{align}
  \label{eq:steinsecond}
  \partial_\nu s_\mu
    = -\,\nabla\cdot\bigl(\partial_\nu v_\mu\bigr)
      - \bigl(\partial_\nu v_\mu\bigr)\cdot g
      - v_\mu \cdot \nabla_z s_\nu ,
\end{align}
where we have used $\partial_\nu g = \nabla_z (\partial_\nu \log p_\theta) =
\nabla_z s_\nu$, so that the $\theta$-derivative of the Stein score requires no
new estimation; it is the output gradient of a quantity already represented
in a differentiable basis.  The only new object is
$\partial_\nu v_\mu$, the change in the velocity field at fixed $z$.  This is
not the second pathwise derivative, because the sample carrying a given $z$
also moves; the two are related by the material derivative along the flow,
\begin{align}
  \label{eq:materialderiv}
  \partial_\nu v_\mu &= a_{\mu\nu}
      - \bigl( v_\nu \cdot \nabla \bigr) v_\mu, \nonumber \\
  a_{\mu\nu}(z) &= \Ew{ \partial_\mu\partial_\nu Z \mid Z = z },
\end{align}
in which $a_{\mu\nu}$ is estimated by regressing second pathwise derivatives
onto the basis exactly as $v_\mu$ was in \eqref{eq:velsolve}, and the advective
correction is assembled from the existing $\beta$.  The recursion closes: no
object beyond second pathwise derivatives is needed at second order, and the
pattern continues to higher orders at the cost of one further regression each
time.  The second-order score follows as
$S_{\mu\nu} = \partial_\nu s_\mu + s_\mu s_\nu$, and thence the
$\alpha$-connections through \eqref{eq:alphaconn2}.

\subsection{Scope and comparison}
\label{app:steinscope}

The transport route needs the output to be continuous, with a differentiable density whose boundary terms vanish, because \eqref{eq:transport} rests entirely on integration by parts.  It needs the
reparameterization \eqref{eq:reparam}, hence smooth pathwise derivatives, which
discrete branching does not admit.  The Gillespie model of
Section~\ref{sec:geodesics} fails both tests: its output is integer-valued and
its randomness is the discrete choice of which reaction fires.  This is why the
main text is built on the trace score, which is indifferent to both.

In exchange, the transport route asks nothing of the simulator's internals.
The interface of Section~\ref{sec:problem} requires each random decision to expose a differentiable log-probability; this one requires only that the simulator return $z$ and $\partial_\theta z$, which any differentiable program can do however its randomness is organized.  For models built from continuous noise, and especially for
simulators available only as differentiable black boxes, it is the more
convenient of the two.

The route has three costs. First, the strong form involves two nested regressions, each with its own basis, and their errors compound; estimating $\nabla\log p$ from samples is also known to degrade rapidly with output dimension. Second, the pointwise score obtained from
\eqref{eq:steinassemble} carries no projection guarantee, so the resulting
$\Ihat$ is not a certified lower bound and may err in either direction; the
certificate of Section~\ref{sec:properties} comes from projecting. Third, the weak form, which keeps the certificate, is by \eqref{eq:steinD} the main estimator with its likelihood-ratio term switched off. What this route adds is the pointwise recovery \eqref{eq:steinassemble}, which the Galerkin construction cannot supply at any basis size.

\subsection{Two further alternatives}
\label{app:otheralternatives}

\paragraph{Direct score outer product.}
If the output density happens to be tractable, the FIM can be
estimated directly as $\Ihat = n^{-1}\sum_i s(z_i)s(z_i)^\top$.  This is not
available in the likelihood-free setting, but it is how the quadrature
references for the mixture models of Table~\ref{tab:systems} are computed, and
it is the object the Galerkin estimator approximates by replacing $s$ with
$\Pi_V s$.

\paragraph{Marginal observed information.}
Given specific observed data $y$ rather than the expected geometry, one may want
the observed information
$G_{ij}(y) = -\partial_i\partial_j \log p_\theta(y)$.  This requires evaluating
$p_\theta(y)$, which can be done by importance sampling over traces if a
suitable proposal is available, but the variance is typically severe and the
proposal problem-specific.  For MBAM, where the object of interest is the
expected information geometry rather than a particular dataset, the moment-based
estimator is the appropriate choice.

\bibliographystyle{apsrev4-2}
\bibliography{refs}

\end{document}


\title{Supplemental Material for ``Sloppy Stochastics: Information Geometry of Simulation-Based Models''}
\author{Mark K.~Transtrum, Michael Kagan, Livia Huang, and Tahir I.~Yusufaly}
\maketitle

Equation, section, figure, and table numbers without the prefix S refer to the main text.

\section{Noisy data across the test suite}
\label{sm:noisy}

We observe each system of Table~\ref{M-tab:systems} through independent Gaussian noise on every output component, with scale $\sigma$ set to about half the output's own standard deviation so that the noise is comparable to the spread of what it measures.
Table~\ref{tab:noisysuite} summarizes the results.
The metric converges across the suite: at $n = 4\times10^3$ the error is a few percent for every system whose weights are healthy.
Accuracy is set mainly by the effective sample size of the importance weights rather than by the system's dimension or type.
The connections carry a larger error, running from $5\%$ to $28\%$ for the tractable systems at the same sample size.

\begin{table}[t]
\centering
\caption{%
  Noisy data across the test suite: relative error of $\hat\I^\eta$ and of the
  $\alpha = 0$ connection against exact references, mean over three seeds at
  $n = 4\times10^3$, with the median effective sample size of the importance
  weights.  Noise scale $\sigma$ as described in the text.  The shifted normal's
  exact connection vanishes, so the entry is the magnitude of the estimate.
  Figure~\ref{fig:noisyrate} follows five of these systems in $n$.%
}
\label{tab:noisysuite}
\begin{ruledtabular}
\begin{tabular}{lrrrr}
System & $\sigma$ & $\hat\I^\eta$ & $\hat\Gamma^\eta$ & ESS \\
\colrule
Bernoulli                & $0.5$ & $0.024$ & $0.053$ & $2963$ \\
Shifted normal           & $0.5$ & $0.036$ & $0.010$ & $1972$ \\
Univariate normal        & $1$   & $0.051$ & $0.184$ & $1972$ \\
Bivariate normal         & $0.5$ & $0.093$ & $0.281$ & $797$ \\
Gaussian mixture         & $1$   & $0.016$ & $0.073$ & $1743$ \\
Bivariate mixture        & $1$   & $0.018$ & $0.067$ & $1140$ \\
Sum of exponentials      & $0.2$ & $0.027$ & $0.075$ & $702$ \\
Gillespie, fast          & $0.5$ & $0.364$ & $0.990$ & $36$ \\
Gillespie, slow          & $0.5$ & $0.172$ & $6.3$   & $309$ \\
Gillespie, intermediate  & $1$   & $0.051$ & $1.22$  & $340$ \\
\end{tabular}
\end{ruledtabular}
\end{table}

The two extreme Gillespie regimes fail for opposite reasons.
The slow binding regime has a good effective sample size and still scatters badly, by $\pm 25\%$ on the metric and worse on the connection.
Its information is determined by rare unbinding events (see Section~\ref{M-sec:rareevents}), and a weighted average over samples that mostly lack the event is noisy however well the weights behave.
A healthy effective sample size is therefore necessary but not sufficient.
In the fast regime the outputs are concentrated in a narrow range, so few traces lie within the noise width of any datum and the weights degenerate.

\begin{figure*}[t]
\centering
\includegraphics[width=\textwidth]{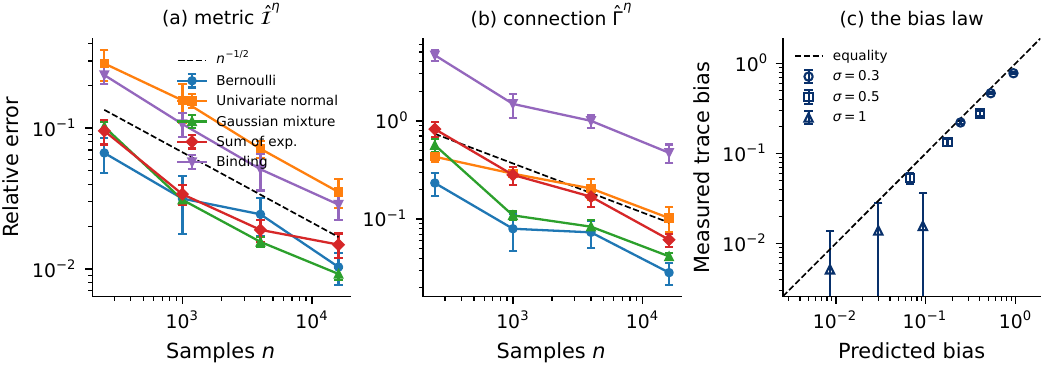}
\caption{%
  Noisy data, convergence.
  (a)~Relative error of $\Ihat^\eta$ against the sample size $n$ for five systems of Table~\ref{M-tab:systems}, each against its exact reference, mean and standard error over five seeds; the dashed line is $n^{-1/2}$.
  (b)~The same for the $\alpha = 0$ connection, which converges at the same rate with a larger constant.
  (c)~Measured trace bias of $\Ihat^\eta$ on the binding reaction against the prediction of \eqref{M-eq:ISbias}, $(\mathrm{tr}\,\J - \mathrm{tr}\,\I^\eta) / (\mathrm{tr}\,\I^\eta\,\mathrm{ESS_h})$, where $\mathrm{ESS_h}$ is the harmonic mean of the per-datum effective sample sizes, at three noise scales and three sample sizes over sixteen seeds; the dashed line is equality.
  The prediction is an upper bound throughout.  At $\sigma = 1$ the measured bias is consistent with zero, which is why those error bars run off the bottom of the logarithmic axis.%
}
\label{fig:noisyrate}
\end{figure*}

Figure~\ref{fig:noisyrate} follows the error in $n$ for five of these systems.
Fitting $\log$ error to $\log n$ gives convergence exponents between $-0.42$ and $-0.57$ for the metric, consistent with the Monte Carlo rate regardless of the output's type or dimension.
The connections converge at similar rates, with exponents between $-0.34$ and $-0.60$, but with errors several times larger than the metric's.

Figure~\ref{fig:noisyrate}(c) confirms the sign and the scale predicted by \eqref{M-eq:ISbias}, on the binding reaction where $\J$ and $\I^\eta$ are both known exactly.
At $\sigma = 0.3$ the prediction gives $0.95$, $0.53$ and $0.24$ against measured $0.778 \pm 0.024$, $0.467 \pm 0.011$ and $0.221 \pm 0.007$.
Across the panel it is an upper bound, within $20\%$ of the measurement wherever the bias is large enough to matter and conservative by more where it is not; at $\sigma = 1$ the measured bias is consistent with zero.

\section{Projection estimator across the test suite}
\label{sm:projsuite}

\begin{figure}[t]
\centering
\includegraphics[width=\columnwidth]{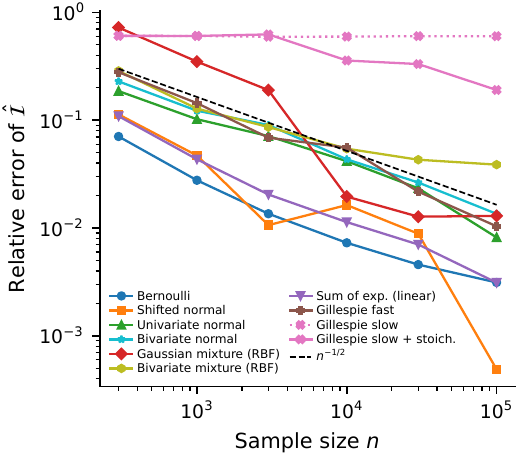}
\caption{%
  Relative Frobenius error of the estimated Fisher information against sample
  size, against exact references, mean over five seeds of independent samples.
  Bases as in Table~\ref{M-tab:systems}: Hermite degree 2 by default, linear for the
  sum of exponentials, and radial basis functions for the two mixtures.  The slow
  Gillespie regime is shown with the default basis (dotted), which misses the
  rare-event direction at every $n$, and with stoichiometric features added
  (solid; Section~\ref{M-sec:rareevents}).%
}
\label{fig:fimconvergence}
\end{figure}

\begin{figure}[t]
\centering
\includegraphics[width=\columnwidth]{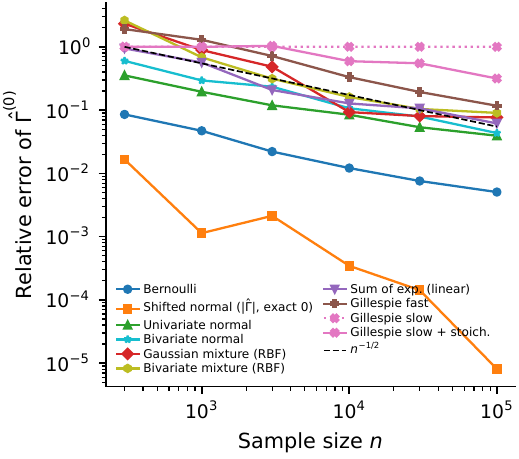}
\caption{%
  Relative Frobenius error of the estimated $\alpha = 0$ connection against
  sample size, against exact references; same runs and bases as
  Figure~\ref{fig:fimconvergence}.  For the shifted normal the exact connection
  vanishes and the plotted quantity is the magnitude of the estimate.%
}
\label{fig:connconvergence}
\end{figure}

Figure~\ref{fig:fimconvergence} shows the relative Frobenius error $\norm{\hat\I - \I}_F / \norm{\I}_F$ of the projection against $n$ for every system of Table~\ref{M-tab:systems}, each with the basis listed there.
Every system whose basis spans the score converges at the Monte Carlo rate.
The exception is the slow binding regime with the default basis, whose error stays at $60\%$ for every $n$ because the basis cannot represent the rare-event direction; with the stoichiometric features of Section~\ref{M-sec:rareevents} added, the error falls to $36\%$ at $n = 10^4$ and $19\%$ at $n = 10^5$, with large scatter between seeds.
Figure~\ref{fig:connconvergence} shows the connection error for the same runs.
The connections converge like the metric but with larger constants, as expected of third-order averages contracted three times with $M^{-1}D$.

\section{Choice of basis: global and modal}
\label{sm:basis}

This section expands the comparison summarized in Section~\ref{M-sec:spectral}.

\begin{figure*}[t]
\centering
\includegraphics[width=\textwidth]{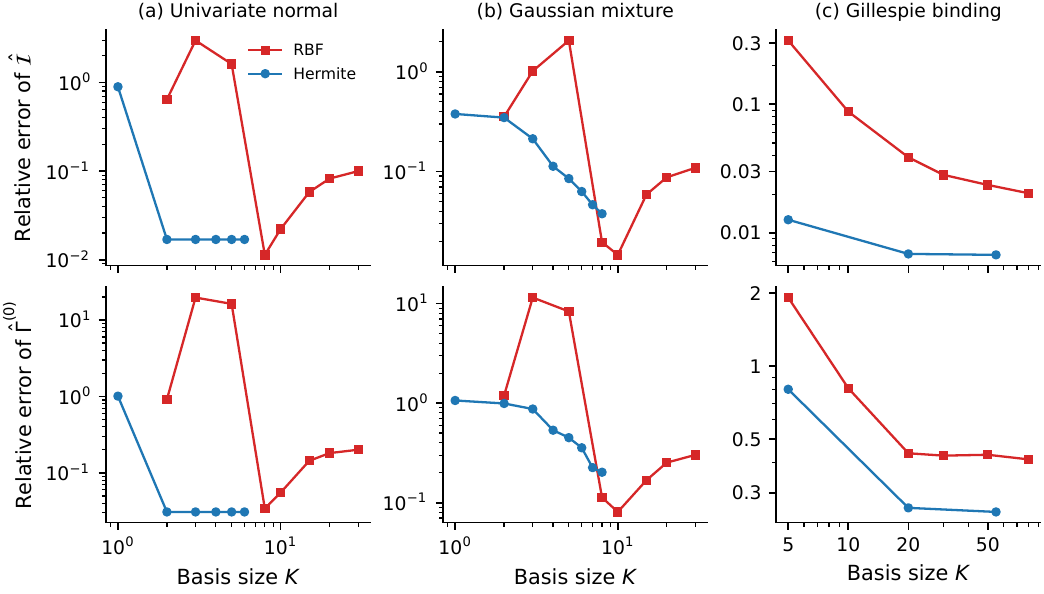}
\caption{%
  Global against modal bases.  Relative error of the Fisher information (top)
  and of the $\alpha = 0$ connection (bottom) against basis size $K$ at
  $n = 10^5$, mean over three seeds, for radial basis functions ($K$ swept) and
  the Hermite basis (degree swept, $K = \binom{d+k}{k} - 1$).  (a)~Univariate
  normal: the score is quadratic, so the Hermite basis is complete at degree two.
  (b)~Gaussian mixture: the score is bimodal and the radial basis wins.
  (c)~Binding reaction, intermediate regime.%
}
\label{fig:fimbasis}
\end{figure*}

Figure~\ref{fig:fimbasis} compares the two classes.
Where the score is smooth and global, as for near-Gaussian outputs, high-dimensional outputs, and lattice-valued counts, the global basis wins decisively.
For the univariate normal it is complete at degree two and flat thereafter, while the radial basis is erratic: catastrophic at $K = 3$--$5$ (errors up to
$300\%$), best at $K = 8$ ($1.1\%$), and worse again as $K$ grows ($10\%$ at
$K = 30$).  For the binding reaction twenty Hermite functions give $0.69\%$
error in the metric and $26\%$ in the connection, against $2.0\%$ and $41\%$
for the best radial basis tried ($K = 80$).  For the sum of exponentials, whose
score is linear in $z$, ten linear functions reach $0.31\%$ at $n = 10^5$ where
thirty radial functions stall at $7\%$.  The global basis is also well
conditioned: the condition number of $\Mhat$ stays between $1$ and about $2$ at
degree two, against $10^2$ to $10^7$ for the radial bases in the same runs.

Where the score is modal the order reverses.
For the Gaussian mixture, whose two well-separated components give a bimodal score, ten radial functions reach $1.5\%$, while the Hermite basis improves steadily with degree but only reaches $3.8\%$ at degree eight.
Neither class is universally better, and the basis should be matched to the score: global by default, modal when the outputs are low-dimensional and multimodal.
Scores concentrated in ways that neither class can represent call for bespoke bases (Section~\ref{M-sec:rareevents}).

Two further observations bear on basis size.
Diagonalizing $M = U\Lambda U^\top$ and rotating the centered features into its eigenbasis writes the estimate as a
sum of rank-one contributions,
\begin{align}
  \label{eq:spectralfim}
  \hat\I = \sum_{k=1}^{K} \frac{ d_k d_k^\top }{ \lambda_k },
  \qquad d_k = U_k^\top D \in \R^N ,
\end{align}
so truncating the sum realizes the hierarchy of Section~\ref{M-sec:properties} explicitly.
It is tempting to read the increments as a criterion for basis size, since a mode carrying no information contributes in sample only through
noise amplified by $1/\lambda_k$, estimated as
\begin{align}
  \label{eq:noisefloor}
  \Delta_k = \frac{ \hat d_k^2 }{ \lambda_k } \;\approx\; \frac{\hat\I_{aa}}{n},
\end{align}
a flat floor independent of $\lambda_k$.
In our experience this criterion fails, for at least two reasons.
First, the approximation substitutes the output score for the trace score.
Appendix~\ref{M-app:bias} of the main text shows that the error is actually $(K/n)(\J - \I)$ rather than $(K/n)\,\I$, which can be large where
the marginalization is extreme.
Second, ordering by $\lambda_k$ is not ordering by information.
For example, on the binding reaction the five most informative modes of a $K = 200$ radial basis sit at $k = 2$, $4$, $5$, $6$ and $200$.

\section{Finite-sample bias: numerical checks}
\label{sm:bias}

This section collects the measurements behind Appendix~\ref{M-app:bias} of the main text.

\paragraph{Fitted against mean residual.}
The table below compares two estimates of the bias at $K = 25$: the shared-sample square, Eq.~\eqref{M-eq:biassquare} of the main text, and the mean-residual term, Eq.~\eqref{M-eq:biasmodes}, which takes the residual of the per-sample integrand about its mean $D_a$ instead of the fitted form.
$\mathcal{R}$ is the ratio of the traces of their sample versions.
It measures how much of the integrand the fitted score explains.
It is not the ratio of shared-sample to disjoint-sample bias, since the disjoint-sample bias also contains $\E{T_3}$ and the centering term (Eq.~\eqref{M-eq:biascompare} of the main text).

\begin{center}
\begin{tabular}{lcc}
\hline\hline
system & $\mathrm{tr}(\J)/\mathrm{tr}(\I)$ & $\mathcal{R}$ \\
\hline
univariate normal            & $1.03$ & $0.14$ \\
Gaussian mixture             & $0.71$ & $1.02$ \\
sum of exponentials          & --- & $8.2$ \\
Gillespie, $t \le 2$         & $9.0$ & $0.98$ \\
Gillespie, fast equilibrium  & $45$ & $1.00$ \\
Gillespie, $t \le 8$         & $31$ & $0.99$ \\
\hline\hline
\end{tabular}
\end{center}

The first column is reported in each system's own parameters, so its entries are comparable only to within an order of magnitude.
The invariant $\lambda_{\min}$ of Eq.~\eqref{M-eq:pencil} of the main text would make the comparison exact; it is available wherever the master-equation reference applies, and equals $0.074$ at the origin of the intermediate regime.
The Gaussian mixture's entry falls below $1$, which Eq.~\eqref{M-eq:tracebound} of the main text would forbid for a score-only simulator.
The mixture is of mixed type, with $Z_a \neq 0$, so its trace is not finer than its output and $\J$ is not a ceiling there.
The sum of exponentials is pure-pathwise, $\ell \equiv 0$, and has no entry.

The fitted form explains most of the integrand only for the univariate normal, where $Z = \omega$, so the trace score \emph{is} the output score and only truncation is left.
Wherever the missing information is large, $\mathcal{R} \approx 1$.
For the pure-pathwise sum of exponentials, where the entire integrand is $\nabla\phi\!\cdot\!Z_a$, the shared-sample bias is eight times the mean-residual term.
On the univariate normal, where $\J \approx \I$, cross-fitting, learning a basis on one half of the samples, and subtracting an estimate of Eq.~\eqref{M-eq:biasmodes} all performed worse than the plain estimator.

\paragraph{Direction dependence.}
For the binding reaction in logarithmic parameters, at $n = 1.5\times10^{4}$, $K = 25$ and $100$ molecules, the table below gives the fraction $v^\top \widehat{\mathcal{B}} v / v^\top \Ihat v$ along the softest eigenvector and the same ratio of matrix traces.
The bias is concentrated in the sloppy direction, and the trace understates it by about an order of magnitude.
At the origin the ratio along the softest direction is $1.0$, so $\lambda_{\min}$ cannot be quoted at this budget.

\begin{center}
\begin{tabular}{lcc}
\hline\hline
$(\log k_f, \log k_r)$ & softest direction & trace \\
\hline
$(0,0)$   & $1.00$ & $0.13$ \\
$(0,-2)$  & $0.07$ & $0.03$ \\
$(-2,0)$  & $0.22$ & $0.05$ \\
$(2,2)$   & $6.80$ & $0.73$ \\
\hline\hline
\end{tabular}
\end{center}

\paragraph{The resolution floor.}
At $(2,2)$ with $K=8$ the floor $v^\top\widehat{\mathcal{B}}v$ along the softest direction measures $3.60$, $0.89$, $0.23$ and $0.11$ for $n = 1.5\times10^4$ through $4.8\times10^5$, with $n\,v^\top \widehat{\mathcal{B}}v$ constant to one percent across that range, while $\lambda_{\min}(\Ihat)$ falls by two orders of magnitude.

\paragraph{Subtraction and shrinkage.}
The subtracted estimate $\Ihat - \widehat{\mathcal{B}}$ leaves the positive semidefinite cone in a substantial fraction of replicates in every case where the correction is large enough to matter, and is less accurate than the uncorrected estimate even in the replicates where it does not.
On the binding reaction at $(0,0)$, $n = 1.5\times10^4$ and $K=25$, the softest eigenvalue of $\Ihat$ exceeds a large-sample reference on the same basis by $45\%$.
The shrinkage of Eq.~\eqref{M-eq:shrink} of the main text reduces that to $5\%$, with the estimate remaining a metric, while plain subtraction undershoots by $78\%$.
On an over-complete basis, a rule that discards modes outright remains better than shrinkage.

\section{Geodesics and boundary confirmation: details}
\label{sm:geodesics}

\paragraph{Geodesic integration.}
Geodesics require the acceleration $a = -\I^{-1}\Gamma_{vv}$ at each step, with the metric from \eqref{M-eq:galerkinfim} and the contracted connection from \eqref{M-eq:connection} at $\alpha = 0$, both estimated with the default Hermite basis of degree two and re-estimated from fresh samples at every step, using the directional contractions of Section~\ref{M-sec:connections}.
We integrate from $\theta_0 = (0,0)$, i.e.\ $k_f = k_r = 1$, in eight initial directions $v_0 = (\cos\alpha, \sin\alpha)$ with $\alpha \in \{0^\circ, 45^\circ, \dots, 315^\circ\}$, using $n = 5000$ samples per step, a fixed step $\Delta t = 0.01$, and $300$ steps at constant speed in parameter space, for a parameter-space length of $3.0$ in each direction.
We use a fixed-step integrator because adaptive schemes read the Monte Carlo noise in the estimated connection as stiffness and collapse the step.
The exact geodesics of Fig.~\ref{M-fig:geodesics} use the same equations and integrator with the exact metric and connection.
Refining the step fivefold changes the exact endpoints by about $0.01$, so the integrator itself contributes negligible error.

\paragraph{Rank test.}
By the rank identity $\mathrm{rank}(\Ihat) = \mathrm{rank}(D)$ (Section~\ref{M-sec:properties}), a boundary is a rank drop of the sensitivity matrix $D$, and can be tested without inverting $M$.
Writing $\hat D = D + E$ with $E$ a sample mean, $\hat D^\top\hat D$ overstates $D^\top D$ by an $N \times N$ matrix $\hat C$ assembled from the same integrand, so an unbiased estimate is $\hat D^\top \hat D - \hat C$.
What distinguishes a boundary of the model from an artifact of the chosen moments is stability as the moment set is enriched, and increasing the Hermite degree is a natural enrichment.
Table~\ref{tab:rankstability} reports the test along the fast-equilibrium ray.
The ratio of squared singular values falls from $0.10$ at the origin to $0.01$ at $c = 1.5$ and is indistinguishable from zero from $c \approx 2$.
The collapse is the same at degrees one, two and three.
The near-null singular vector rotates onto the predicted direction, from $16^\circ$ off the diagonal at the origin to within $2^\circ$ from $c = 1.5$ on.

\begin{table}[t]
\centering
\caption{%
  Rank test along the fast-equilibrium ray $\theta = (c,c)$, $n = 2\times10^4$,
  four seeds.  Debiased ratio $\sigma_2^2/\sigma_1^2$ of $D^\top D$ for the Hermite
  basis of degree one to three; agreement across degrees is the confirmation
  that the rank drop belongs to the model rather than to the moments.  Last
  column: angle between the near-null singular vector (degree two) and the
  predicted direction $(1,1)/\sqrt2$.%
}
\label{tab:rankstability}
\begin{ruledtabular}
\begin{tabular}{ccccc}
$c$ & degree 1 & degree 2 & degree 3 & angle \\
\colrule
0.0 & $0.096$     & $0.101$     & $0.101$     & $16.2^\circ$ \\
1.0 & $0.044$     & $0.043$     & $0.043$     & $7.0^\circ$ \\
1.5 & $0.012$     & $0.010$     & $0.011$     & $1.7^\circ$ \\
2.0 & $-0.0003$   & $-0.0023$   & $-0.0012$   & $1.4^\circ$ \\
3.0 & $-0.0001$   & $-0.0010$   & $0.0018$    & $1.3^\circ$ \\
\end{tabular}
\end{ruledtabular}
\end{table}

\paragraph{The sample-size criterion.}
The criterion $n \gtrsim \lambda_{\min}^{-1}$ of Section~\ref{M-sec:cost} errs on the optimistic side: along the fast-equilibrium ray at $n = 2\times10^4$ it permits estimation out to $c \approx 2.2$, whereas the estimate departs from the exact metric near $c \approx 1.5$, an order of magnitude in $n$.

\section{Implementation notes}
\label{app:implementation}

The estimators are implemented in Julia in the package
\texttt{SloppyStochastics.jl}, using \texttt{ForwardDiff.jl} for trace
differentiation.  Three details matter for performance.

\paragraph{Basis construction.}
The default basis is the Hermite basis of Section~\ref{M-sec:spectral}: products
of normalized probabilists' Hermite polynomials of total degree at most two, in
output coordinates whitened by the sample mean and covariance.  It is rebuilt
from the samples at each step of a geodesic, which costs one covariance
factorization and keeps $\kappa(\Mhat)$ near unity as $\theta$ varies.  Gaussian
radial basis functions remain available for multimodal outputs; they are placed
at sample quantiles in one dimension and by a farthest-point (maximin)
construction in higher dimensions, with bandwidths set by a covering-radius
heuristic.

\paragraph{Batched differentiation.}
A naive implementation differentiates each trajectory's closure separately,
which is expensive because each closure captures trajectory data of a different
length.  Instead we pad all trajectories to a common maximum length, store
states, waiting times, and reaction indices in fixed-size arrays with a validity
mask, and define a single function taking the trajectory data as explicit
arguments.  The derivative computation is then compiled once and mapped over
all trajectories.

\paragraph{Linear algebra.}
$\Mhat$ is factored by Cholesky decomposition where possible, with a
pseudoinverse fallback when it is numerically singular.  Because
$\kappa(\Mhat)$ is the dominant control on accuracy
(Section~\ref{M-sec:basissize}), it is worth monitoring directly during any
geodesic integration; a sudden rise signals that the basis has become
inappropriate for the current parameter values.
